\pdfoutput=1
\documentclass[aps,prl,reprint,amsmath,amssymb,superscriptaddress]{revtex4-2}
\usepackage[T1]{fontenc}
\usepackage{graphicx}
\usepackage{bm}
\usepackage{booktabs}
\usepackage[hidelinks]{hyperref}
\hypersetup{
  pdftitle={The blind spot of quantum geometry in fractional Chern insulators},
  pdfauthor={Zhengyue Chen and Sheng Ran},
}

\newcommand{\tr}{\operatorname{tr}}

\begin{document}
\title{The blind spot of quantum geometry in fractional Chern insulators}
\author{Zhengyue Chen}
\affiliation{Department of Physics, Washington University in St. Louis,
St. Louis, Missouri 63130, USA}
\affiliation{Institute of Materials Science \& Engineering, Washington University
in St. Louis, St. Louis, Missouri 63130, USA}
\author{Sheng Ran}
\email{Contact author: rans@wustl.edu}
\affiliation{Department of Physics, Washington University in St. Louis,
St. Louis, Missouri 63130, USA}
\date{December 2026}

\begin{abstract}
Quantum geometry is widely used to assess the stability of fractional Chern insulators (FCIs).
Away from ideality, however, the quantum geometric tensor (QGT) does not, in general, determine
the finite-momentum form factors entering the projected interaction. How strongly this missing
information affects FCI stability remains unclear. Here we construct a continuous family of Chern
bands with identical QGT at every momentum, dispersion, Chern number, orbital content, and
hopping range, but tunable finite-momentum form factors. Exact diagonalization of twelve particles
at filling $1/3$ under the same nearest-neighbor repulsion reveals that, within this family, the relative
variation in the many-body gap is of the order of the trace-condition violation near ideality, while
the gaps differ by factors of two to five farther away. At still larger deviations, one band exhibits
the characteristic signatures of a Laughlin-type FCI while the other does not. Our results establish
a limitation intrinsic to the QGT as a predictor of FCI stability and identify the finite-momentum
structure of Bloch wave functions as an independent degree of freedom for tuning correlated phases
at fixed quantum geometry.
\end{abstract}
\maketitle

\textit{Introduction.---}A fractional Chern insulator (FCI) is the lattice version of a
fractional quantum Hall state: strongly interacting particles partially fill a topological Chern band~\cite{Haldane1988}, even at zero net magnetic flux,
and form a topologically ordered, incompressible liquid hosting fractionally charged excitations. The idea became concrete once nearly flat Chern bands
were found in simple tight-binding models~\cite{Tang2011,Sun2011,Neupert2011} and exact
diagonalization showed Laughlin-like ground states in
them~\cite{Sheng2011,RegnaultBernevig2011,BergholtzLiu2013,ParameswaranRoySondhi2013,LiuBergholtz2024}.
Experimentally they were first seen in a magnetic field, in a graphene
heterostructure~\cite{Spanton2018} and in magic-angle graphene~\cite{Xie2021}, and then at zero field, in twisted MoTe$_2$~\cite{Cai2023,Zeng2023,Park2023,Xu2023} and rhombohedral
graphene~\cite{Lu2024}.

\begin{figure}[t]
\centering
\includegraphics[width=\columnwidth]{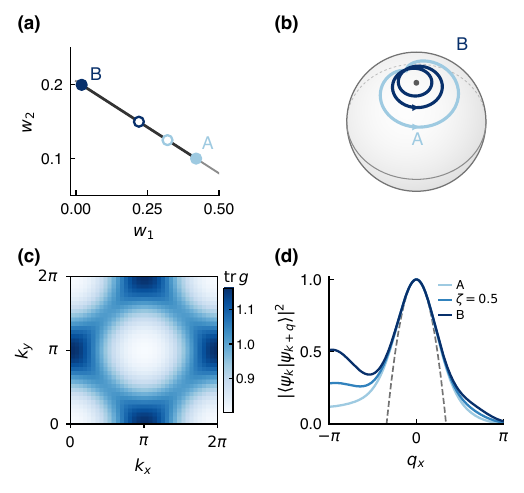}
\caption{\textbf{The construction and what the QGT sees.}
(a) Loop weights $(w_1,w_2)$ at $w_3=0.02$; every point on the grey line
$w_1+4w_2+9w_3=1$ gives the same speed and hence the same QGT. Filled
circles: $G_A$, $G_B$; open circles: $G(1/4)$, $G(1/2)$ (second block of $A$, first block of $B$).
(b) The loops $u(k_x)$ of $A$ and $B$ at $s^2=0.8$ on the unit sphere (projected; back half faded): same speed, but $A$
goes once around a wide loop, $B$ twice around a narrow one.
(c) $\tr g(\bm k)$ at $s^2=0.8$, the same for every $\zeta$ to $10^{-10}$, as are
$\Omega(\bm k)$, the dispersion, and $C=-1$.
(d) Form factor along $q_x$ at $\bm k=(\pi/2,0)$ for $\zeta=0$ ($A$), $0.5$ (middle
shade), and $1$ ($B$): one curvature $1-g_{xx}q_x^2$ (dashed), different at finite $q$.}
\label{fig:construction}
\end{figure}

\begin{figure*}[tb]
\centering
\includegraphics[width=\textwidth]{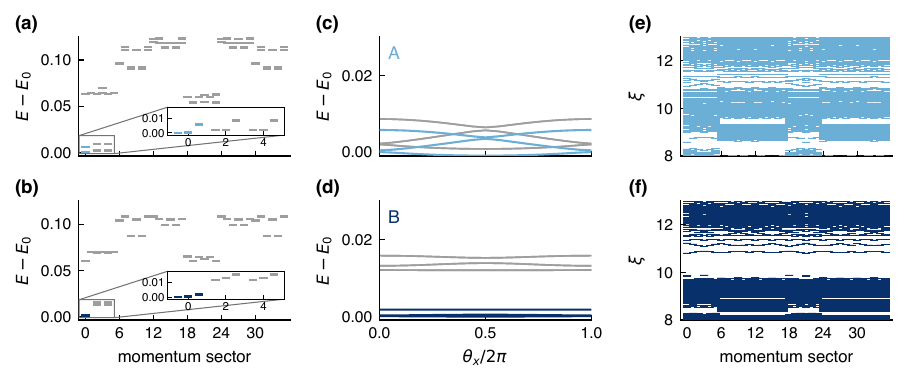}
\caption{\textbf{Same quantum geometry, one FCI and one not.} $s^2=0.55$ ($T\approx3.5$), $N=12$, $6\times6$ torus;
top row band $A$ ($\zeta=0$), bottom row band $B$ ($\zeta=1$).
(a),(b) Lowest levels in each momentum sector, measured from the ground state. The three lowest levels of the sector
$\bm K=0$, where the counting rule places the Laughlin states, are colored. For $B$ they are separated from all other levels by
$\Delta=0.010V_1$, six times their splitting; for $A$, levels of $\bm K=(0,\pm2\pi/3)$ lie among them. Insets: zoom below $0.018V_1$.
(c),(d) Spectral flow along $\theta_x$ in these sectors: the three states (colored) of $A$ cross other levels (grey) three
times; those of $B$ never do.
(e),(f) Particle entanglement spectrum, $N_A=3$. For $B$ an entanglement gap separates exactly $4872$ levels; for $A$ there
is no gap at that count. The many-body Chern number of the three states is $C=-1$ for $B$ and undefined for $A$, whose
states are not isolated under flux.}
\label{fig:slice}
\end{figure*}

Which Chern bands host an FCI? Because the Laughlin state is understood in the lowest Landau
level, the answer has been sought in how closely a band imitates one, phrased in
quantum geometry. For a band with cell-periodic states $|u_{\bm k}\rangle$ and projector
$P_{\bm k}=|u_{\bm k}\rangle\langle u_{\bm k}|$, the quantum geometric tensor
(QGT)~\cite{ProvostVallee1980}
\begin{equation}
 Q_{ij}(\bm k)=\langle\partial_iu_{\bm k}|(1-P_{\bm k})|\partial_ju_{\bm k}\rangle
 =g_{ij}-\tfrac{i}{2}\epsilon_{ij}\Omega
 \label{eq:qgt}
\end{equation}
collects the quantum metric $g$, which measures how fast the state changes with momentum,
and the Berry curvature $\Omega$, which measures how much it winds. Every band obeys $\tr g\ge|\Omega|$; the lowest Landau
level saturates this bound with uniform curvature. A lattice band that saturates it at every $\bm k$ is called
ideal~\cite{Roy2014,Claassen2015,Jackson2015,Ledwith2020,WangCanoMillis2021,MeraOzawa2021Kahler,Ledwith2023,Estienne2023},
and an ideal flat band with uniform curvature hosts exact Laughlin zero modes. The violation of the trace condition,
\begin{equation}
 T=\int\!\frac{d^2k}{2\pi}\,\big(\tr g-|\Omega|\big)=\int\!\frac{d^2k}{2\pi}\,\tr g-|C|\ \ge0,
 \label{eq:T}
\end{equation}
(the second form holds when $\Omega$ has one sign, as for every band studied here),
together with the spread of the Berry curvature, has become the working indicator of FCI
stability in moir\'e
bands~\cite{Jackson2015,Ledwith2020,Parker2026,Abouelkomsan2023,Reddy2023,Dong2023,MoralesDuran2024}.

However, FCI stability is governed by the interaction projected onto the band. The question is therefore whether the QGT
contains enough information to determine the projected interaction and its many-body consequences. For an ideal Chern band
it does, for interactions coupling to the total density: the holomorphic structure behind the trace condition lets the
metric determine the full form factor~\cite{Calabi1953,Avdoshkin2022,Estienne2023}, and hence the projected interaction.

Away from ideality no such guarantee exists. The metric fixes only the leading variation of the overlap between nearby
Bloch states,
\begin{equation}
 |\langle u_{\bm k}|u_{\bm k+\bm q}\rangle|^2=1-g_{ij}(\bm k)\,q_iq_j+O(q^3),
 \label{eq:ff}
\end{equation}
and not the form factor at finite momentum transfer, which also enters the projected
interaction~\cite{HiddenScales2025,WangSimon2024,LiuGeneralized2025,Hu2026}. Its importance is hard to assess because
tuning band parameters generally changes the QGT and the finite-momentum form factors together. It is unclear whether the
information missing from the QGT only produces small corrections to the FCI gap or can change the many-body ground state,
and how this evolves away from ideality.

Here we isolate this freedom with a continuous family of Chern bands that have identical QGT at every momentum, identical
dispersion, orbital positions and hopping range, and tunable finite-momentum form factors [Fig.~\ref{fig:construction}].
At filling $1/3$ and with the same nearest-neighbor repulsion, the many-body gap varies by several percent near ideality
and by factors of two to five at larger trace-condition violation. Farther from ideality, two bands with exactly the same
quantum geometry give opposite outcomes in all four diagnostics of a Laughlin-type FCI on a 36-cell torus
[Fig.~\ref{fig:slice}]. Complete knowledge of the quantum metric and Berry curvature throughout the Brillouin zone can
therefore leave the stability of an FCI undetermined, and the finite-momentum structure of Bloch states is an independent
handle with which the many-body gap can be raised at fixed quantum geometry.

\textit{Construction.---}We start from a two-orbital Chern band and add orbitals in a
way that changes the form factors but not the QGT. The base is the checkerboard model~\cite{Sun2011}: nearest-neighbor
hopping between the two sublattices of a square lattice with phases $e^{\pm i\pi/4}$, and second-neighbor hopping whose sign
alternates between the two directions and between the sublattices. Its lower band $|v_{\bm k}\rangle\in\mathbb C^2$ has
$C=-1$ and trace defect $T=0.006$, so it is nearly ideal. Let $u(k_x)\in\mathbb R^7$ be a closed real curve of constant
speed $s$ on the unit sphere, and build the $14\times2$ isometry $J(k_x)$ whose first column is
$u_p(k_x)$ in the upper seven orbitals and whose second column is $u_q(k_x)$ in the lower
seven. The lifted band is
\begin{equation}
 |\psi_{\bm k}\rangle=J(k_x)\,|v_{\bm k}\rangle .
 \label{eq:lift}
\end{equation}
Because a real unit vector has $\langle u|\partial u\rangle=\tfrac12\partial|u|^2=0$, the
loops carry no Berry connection, and because their speed is $s$, the lift adds to the QGT only the metric of the curve:
\begin{equation}
 Q[\psi]=Q[v]+s^2\,dk_x\otimes dk_x\qquad\text{for every loop of speed }s.
 \label{eq:identity}
\end{equation}
The shape of the loop drops out of Eq.~\eqref{eq:identity}, but not out of the form factors:
$\langle\psi_{\bm k}|\psi_{\bm k'}\rangle$ contains the overlap $\langle u(k_x)|u(k'_x)\rangle$ of the loop with itself at
finite separation, which depends on where the loop goes. The lift therefore adds $s^2$ to the trace defect,
$T=2\pi(s^2+0.001)$, and leaves a freedom that the QGT cannot see.

We use the simplest family of such loops. With the seven trigonometric functions
$\phi(k)=(1,\cos k,\sin k,\cos2k,\sin2k,\cos3k,\sin3k)$ and $u=C\phi$, the Gram matrix
$G=C^{\mathsf T}C$ is taken diagonal,
\begin{equation}
 G=\operatorname{diag}\big(g_0,\,s^2w_1,s^2w_1,\,s^2w_2,s^2w_2,\,s^2w_3,s^2w_3\big),
 \label{eq:gram}
\end{equation}
with $g_0=1-s^2\sum_mw_m$, so $|u|^2=1$ identically, $|\partial u|^2=s^2(w_1+4w_2+9w_3)$, and
$c(q)\equiv\langle u(k_x)|u(k_x+q)\rangle=g_0+s^2\sum_mw_m\cos mq$. Any weights on the line
$w_1+4w_2+9w_3=1$ give speed $s$ [Fig.~\ref{fig:construction}(a)]. Band $A$ puts most of
its weight on the first harmonic, $w^A=(0.42,0.10,0.02)$, and band $B$ on the second,
$w^B=(0.02,0.20,0.02)$ [Fig.~\ref{fig:construction}(b)]. The segment
$G(t)=(1-t)G_A+tG_B$ stays on the line, and we let the two blocks of $J$ use
$t=\zeta/2$ and $t=\tfrac14+\tfrac34\zeta$, so that $\zeta=0$ is band $A$ and $\zeta=1$
is band $B$. We call $\zeta\in[0,1]$ the \emph{blind coordinate}: along it the QGT, the
dispersion, the Chern number, the orbital content and the hopping range are fixed exactly
[Fig.~\ref{fig:construction}(c)], and only the finite-$q$ form factors move
[Fig.~\ref{fig:construction}(d)].

In this family the freedom has a simple meaning. Since $c(q)$ does not depend on $k_x$, the lift multiplies the projected
density of each sublattice by $c(q_x)$: with an inter-sublattice interaction $V(\bm q)$ the lifted band is exactly the base
band with $V(\bm q)\,c_p(q_x)\,c_q(q_x)$~\cite{SM}. Each sublattice density is smeared along $x$ over up to three cells; the
variance of the smearing equals the added metric $s^2$ whatever the weights, and $\zeta$ changes its shape (compare the
effective interaction range of Ref.~\cite{Emanuel2025}). Because the loop is a finite Fourier series, the hopping has finite
range, at most seven cells in $x$. The Hamiltonian $H_{\bm k}=J\,h_{\bm k}J^{\dagger}+4(1-JJ^{\dagger})$, with $h_{\bm k}$
the checkerboard model, gives the checkerboard dispersion for every $(\zeta,s^2)$, isolated by a gap of order one, and the
orbitals of each block sit on one sublattice at positions common to the family, so we compare two band projectors in one
fixed Hilbert space~\cite{SM}. Matched geometry with different interacting physics is known in the continuum:
Landau-level mixtures with equal mean $\tr g$ and Berry curvature have very different gaps at
$\nu=1/3$~\cite{ZhangSarkar2025}, and bands with identical QGT differ in the closure of the projected density
algebra~\cite{WangSimon2024} and in exciton-condensate stiffness~\cite{Zou2026}. Here the QGT at every momentum, the
dispersion and the bare interaction are fixed within one finite-range lattice family, and the Laughlin diagnostics are
followed along a continuous coordinate.

\begin{figure}[tb]
\centering
\includegraphics[width=\columnwidth]{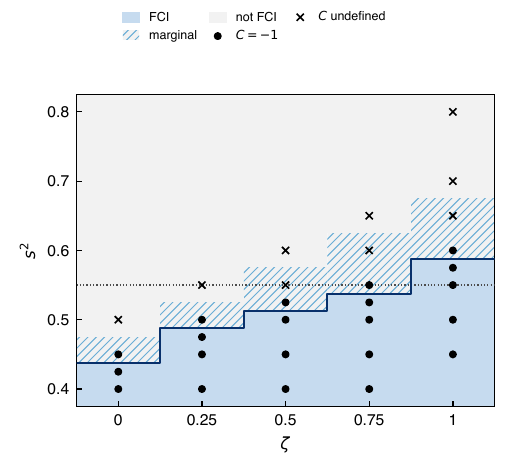}
\caption{\textbf{Phase diagram on the blind plane} ($6\times6$ torus, $N=12$, nearest-neighbor
$V_1$). Blue: FCI, all four tests passed; solid line: its upper edge. Hatched: Laughlin triplet at zero twist, but under
flux its gap to the next level is below its splitting ($5$ cells) or a level crosses it ($3$ cells). Grey: no Laughlin
triplet. Points: many-body Chern number of the triplet, filled $C=-1$, cross undefined. Shading above $s^2=0.70$ at
$\zeta=\tfrac14,\tfrac12,\tfrac34$ and below $0.45$ at $\zeta=1$ is continued from neighboring cells, not computed. Dotted
line: the slice of Fig.~\ref{fig:slice}.}
\label{fig:map}
\end{figure}

\begin{figure*}[tb]
\centering
\includegraphics[width=\textwidth]{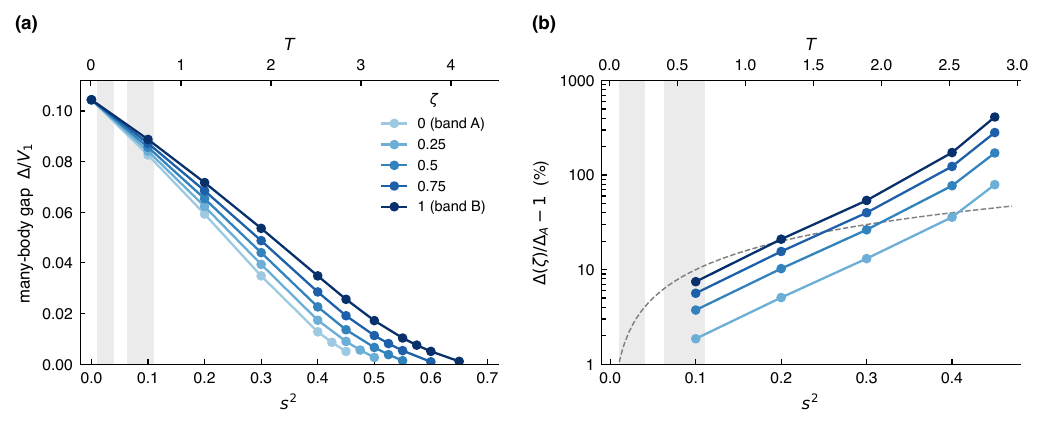}
\caption{\textbf{How much the blind data move the gap} ($N=12$). (a) Many-body gap along the five rows
$\zeta=0,\tfrac14,\tfrac12,\tfrac34,1$ of Fig.~\ref{fig:map} versus $s^2$, where the three lowest levels are the Laughlin
triplet; top axis $T=2\pi(s^2+0.001)$. Grey bands: twisted MoTe$_2$ (left) and magic-angle
graphene (right)~\cite{Sharma2024,Ledwith2020,Parker2026}. (b) Gaps relative to band $A$, logarithmic scale; dashed line:
$s^2$. Band $A$ loses the triplet between $s^2=0.45$ and $0.50$.}
\label{fig:defect}
\end{figure*}

\textit{Recognizing a fractional Chern insulator.---}We fill the lifted band to $\nu=1/3$
with $N=12$ spinless fermions on a $6\times6$ torus ($3.5\times10^7$ states per momentum
sector), add a nearest-neighbor density repulsion $V_1$ on the checkerboard lattice, project it onto the band, and
diagonalize exactly in every sector; the band dispersion, the same for every $\zeta$ and $s^2$, is dropped. The
interaction is blind to the orbital index and is the same operator throughout. A Laughlin
$1/3$ state on a torus has three ground states in sectors fixed by a counting
rule~\cite{RegnaultBernevig2011,BernevigRegnault2012}---here all at zero momentum---separated by a gap $\Delta$ from all
other levels [Fig.~\ref{fig:slice}(a,b)]; a period-three density wave also gives three states, but in sectors that differ
by its wave vector and with a Bragg peak in $S(\bm q)$ growing as $N^2$~\cite{Sheng2011}. Under flux insertion $\theta$ the
three states must remain the lowest, with a gap to the next level larger than their splitting
[Fig.~\ref{fig:slice}(c,d)]. The particle entanglement spectrum (PES)~\cite{LiHaldane2008,Sterdyniak2011} of the
three-state mixture at $N_A=3$ must show an entanglement gap below exactly $4872$ levels, the number of
$(1,3)$-admissible configurations of three particles on $36$ orbitals [Fig.~\ref{fig:slice}(e,f)]. Finally the many-body
Chern number of the three-state bundle~\cite{NiuThoulessWu1985} must be $C=-1$, giving $\sigma_{xy}=-\tfrac13\,e^2/h$ per
state. A point that passes all four tests is called an FCI. The tests are applied wherever the three lowest levels are
the Laughlin triplet; elsewhere the zero-twist spectrum decides. Conventions, and the same analysis for $N=8$ and $N=10$,
are in the Supplemental Material~\cite{SM}.

\textit{One horizontal slice.---}Figure~\ref{fig:slice} compares the two ends of the
blind coordinate at $s^2=0.55$. The single-particle inputs agree in everything quantum geometry measures
[Fig.~\ref{fig:construction}(c)], with $T\approx3.5$. The many-body outputs disagree in every FCI
diagnostic. Band $B$ passes all four tests: it is a Laughlin-type FCI at the resolution of this torus, with a gap of
$0.010V_1$, six times the splitting of its three states. Band $A$ fails all four, because the sectors
$\bm K=(0,\pm2\pi/3)$ come down: its nine lowest states lie three in each of $\bm K=0$ and $(0,\pm2\pi/3)$, levels of the
latter fall below the third $\bm K=0$ state and cross the three $\bm K=0$ states under flux, and the entanglement spectrum
does not resolve the Laughlin count. The two bands differ only in the data of Fig.~\ref{fig:construction}(d).

\textit{The phase diagram.---}Figure~\ref{fig:map} shows the plane. At small $s^2$
every $\zeta$ is an FCI: there the QGT-blind data are too weak to matter. The FCI region
ends at $s^2=0.425$ for $\zeta=0$ and at $0.575$ for $\zeta=1$, and its boundary rises monotonically with
$\zeta$: the blind coordinate moves it by $0.15$ in $s^2$, or $0.9$ in $T$. The boundary is set by the
flux test. Above it lies a strip in which the three lowest states are still the Laughlin triplet but are not isolated
under flux; in five of its eight cells nothing crosses and the $N_A=3$ count and $C=-1$ still hold, in the other three a
level crosses and the count is lost. We assign the strip to neither side; it measures how well the boundary is known,
$0.025$ in $s^2$, a sixth of its displacement along $\zeta$. Using the zero-twist gap
alone~\cite{LiuRepellin2012,Jackson2015} moves the boundary up by one cell in four of the five columns. Changing the
interaction moves the boundary but not the order: at $N=8$, for a smooth exponential repulsion or with
$V_2=0.25V_1$, band $A$ again loses the triplet first or neither band does~\cite{SM}. Wherever the boundary is reached,
band $A$ reaches it first.

\textit{Finite size and torus shape.---}Smaller tori give the same order and a different boundary. With $N=8$ on
$6\times4$ and $N=10$ on $6\times5$ the FCI region extends to $s^2=0.70$--$0.90$ and
$0.70$--$0.85$~\cite{SM}. The reason is visible in Fig.~\ref{fig:slice}(b): on $6\times6$ the lowest excitation above the
triplet has momentum $(0,\pm2\pi/3)$; it comes down quickly with $s^2$, and the structure factor grows a single peak, at
$\bm q=(0,4\pi/3)$, which at $s^2=0.8$ reaches a fifth of the value of a period-three charge order and barely depends on
size~\cite{SM}. Tori whose length along $y$ is not a multiple of three lack this momentum, so the competing state is
frustrated and the liquid survives to larger $s^2$. The two other tori that contain it, $4\times6$ ($N=8$) and
$5\times6$ ($N=10$), show the same low states, and on $5\times6$ the zero-twist gap closes where it does on $6\times6$,
near $s^2=0.5$ for band $A$ and $0.65$--$0.7$ for band $B$~\cite{SM}. We therefore take the largest torus as the reference and do not regard the boundary position as converged. The
order is the same on all five tori: from $s^2\approx0.3$ on band $B$ has the larger gap, and wherever a gap closes that of
band $A$ closes first.

\textit{Gap at fixed geometry versus defect.---}Figure~\ref{fig:defect} follows the gap
along the five rows of Fig.~\ref{fig:map}. At $s^2=0$ all $\zeta$ coincide; as $s^2$ grows the gaps separate
continuously, with band $B$ on top. At small defect the separation is of the order of the defect: $\Delta_B/\Delta_A-1$ is
$0.74\,s^2$, $1.05\,s^2$ and $1.8\,s^2$ at $s^2=0.1$, $0.2$ and $0.3$, with $s^2\approx T/2\pi$. On the smaller tori it
has the same scale, while its sign at $s^2\le0.2$ depends on the torus~\cite{SM}. Beyond that the separation grows faster
than the defect: band $B$ is the more stable FCI by a factor of $1.5$ at $s^2=0.30$, $2.7$ at $0.40$ ($T\approx2.5$) and
$5$ at $0.45$, until band $A$ loses the triplet between $s^2=0.45$ and $0.50$ ($T\approx3$). In terms of $T$, bands identical in everything the QGT reports differ in FCI gap by order
$T/2\pi$ for $T\lesssim2$, several percent for present materials, by a factor of two to five at
$T\approx2.2$--$2.8$, and in phase at $T\approx2.8$--$3.6$.

\textit{Discussion.---}Our results establish a limitation of quantum geometry as a predictor of FCI stability that is
intrinsic to the QGT, not a consequence of averaging over the Brillouin zone: even with its full momentum dependence, the
QGT does not in general determine the many-body gap for a given interaction. The origin is transparent in our
construction: the metric fixes the variance of the spatial smearing of the projected density but not its higher moments,
which modify the projected interaction without changing the QGT. Their effect on the gap is small near ideality in our
family but substantial farther away, where geometrically identical bands show distinct FCI signatures. This supports
geometric criteria near ideality but does not establish a universal bound on their accuracy. The nature of the competing
state at large $s^2$ and the phase boundary in the thermodynamic limit remain open. Conversely, the information missing
from the QGT is an independent handle on correlated phases: FCI stability can be enhanced at fixed quantum geometry by
shaping the finite-momentum structure of Bloch states. Our construction provides a controlled way to test geometry-based
predictions in other flat-band systems and to develop criteria beyond the QGT.

\begin{acknowledgments}
Computational resources were
provided by Washington University Research Infrastructure Services.
\end{acknowledgments}

\noindent\textit{Data availability.---}The data shown in the figures of this Letter and of the Supplemental Material,
and the code used for the exact diagonalization, flux insertion, entanglement spectra and many-body Chern numbers, are
openly available~\cite{DataDeposit}.

\bibliography{refs}

\begin{thebibliography}{47}%
\makeatletter
\providecommand \@ifxundefined [1]{%
 \@ifx{#1\undefined}
}%
\providecommand \@ifnum [1]{%
 \ifnum #1\expandafter \@firstoftwo
 \else \expandafter \@secondoftwo
 \fi
}%
\providecommand \@ifx [1]{%
 \ifx #1\expandafter \@firstoftwo
 \else \expandafter \@secondoftwo
 \fi
}%
\providecommand \natexlab [1]{#1}%
\providecommand \enquote  [1]{``#1''}%
\providecommand \bibnamefont  [1]{#1}%
\providecommand \bibfnamefont [1]{#1}%
\providecommand \citenamefont [1]{#1}%
\providecommand \href@noop [0]{\@secondoftwo}%
\providecommand \href [0]{\begingroup \@sanitize@url \@href}%
\providecommand \@href[1]{\@@startlink{#1}\@@href}%
\providecommand \@@href[1]{\endgroup#1\@@endlink}%
\providecommand \@sanitize@url [0]{\catcode `\\12\catcode `\$12\catcode `\&12\catcode `\#12\catcode `\^12\catcode `\_12\catcode `\%12\relax}%
\providecommand \@@startlink[1]{}%
\providecommand \@@endlink[0]{}%
\providecommand \url  [0]{\begingroup\@sanitize@url \@url }%
\providecommand \@url [1]{\endgroup\@href {#1}{\urlprefix }}%
\providecommand \urlprefix  [0]{URL }%
\providecommand \Eprint [0]{\href }%
\providecommand \doibase [0]{https://doi.org/}%
\providecommand \selectlanguage [0]{\@gobble}%
\providecommand \bibinfo  [0]{\@secondoftwo}%
\providecommand \bibfield  [0]{\@secondoftwo}%
\providecommand \translation [1]{[#1]}%
\providecommand \BibitemOpen [0]{}%
\providecommand \bibitemStop [0]{}%
\providecommand \bibitemNoStop [0]{.\EOS\space}%
\providecommand \EOS [0]{\spacefactor3000\relax}%
\providecommand \BibitemShut  [1]{\csname bibitem#1\endcsname}%
\let\auto@bib@innerbib\@empty
\bibitem [{\citenamefont {Haldane}(1988)}]{Haldane1988}%
  \BibitemOpen
  \bibfield  {author} {\bibinfo {author} {\bibfnamefont {F.~D.~M.}\ \bibnamefont {Haldane}},\ }\bibfield  {title} {\bibinfo {title} {Model for a quantum {H}all effect without {L}andau levels: Condensed-matter realization of the ``parity anomaly''},\ }\href@noop {} {\bibfield  {journal} {\bibinfo  {journal} {Phys. Rev. Lett.}\ }\textbf {\bibinfo {volume} {61}},\ \bibinfo {pages} {2015} (\bibinfo {year} {1988})}\BibitemShut {NoStop}%
\bibitem [{\citenamefont {Tang}\ \emph {et~al.}(2011)\citenamefont {Tang}, \citenamefont {Mei},\ and\ \citenamefont {Wen}}]{Tang2011}%
  \BibitemOpen
  \bibfield  {author} {\bibinfo {author} {\bibfnamefont {E.}~\bibnamefont {Tang}}, \bibinfo {author} {\bibfnamefont {J.-W.}\ \bibnamefont {Mei}},\ and\ \bibinfo {author} {\bibfnamefont {X.-G.}\ \bibnamefont {Wen}},\ }\bibfield  {title} {\bibinfo {title} {High-temperature fractional quantum {H}all states},\ }\href@noop {} {\bibfield  {journal} {\bibinfo  {journal} {Phys. Rev. Lett.}\ }\textbf {\bibinfo {volume} {106}},\ \bibinfo {pages} {236802} (\bibinfo {year} {2011})}\BibitemShut {NoStop}%
\bibitem [{\citenamefont {Sun}\ \emph {et~al.}(2011)\citenamefont {Sun}, \citenamefont {Gu}, \citenamefont {Katsura},\ and\ \citenamefont {Das~Sarma}}]{Sun2011}%
  \BibitemOpen
  \bibfield  {author} {\bibinfo {author} {\bibfnamefont {K.}~\bibnamefont {Sun}}, \bibinfo {author} {\bibfnamefont {Z.}~\bibnamefont {Gu}}, \bibinfo {author} {\bibfnamefont {H.}~\bibnamefont {Katsura}},\ and\ \bibinfo {author} {\bibfnamefont {S.}~\bibnamefont {Das~Sarma}},\ }\bibfield  {title} {\bibinfo {title} {Nearly flatbands with nontrivial topology},\ }\href@noop {} {\bibfield  {journal} {\bibinfo  {journal} {Phys. Rev. Lett.}\ }\textbf {\bibinfo {volume} {106}},\ \bibinfo {pages} {236803} (\bibinfo {year} {2011})}\BibitemShut {NoStop}%
\bibitem [{\citenamefont {Neupert}\ \emph {et~al.}(2011)\citenamefont {Neupert}, \citenamefont {Santos}, \citenamefont {Chamon},\ and\ \citenamefont {Mudry}}]{Neupert2011}%
  \BibitemOpen
  \bibfield  {author} {\bibinfo {author} {\bibfnamefont {T.}~\bibnamefont {Neupert}}, \bibinfo {author} {\bibfnamefont {L.}~\bibnamefont {Santos}}, \bibinfo {author} {\bibfnamefont {C.}~\bibnamefont {Chamon}},\ and\ \bibinfo {author} {\bibfnamefont {C.}~\bibnamefont {Mudry}},\ }\bibfield  {title} {\bibinfo {title} {Fractional quantum {H}all states at zero magnetic field},\ }\href@noop {} {\bibfield  {journal} {\bibinfo  {journal} {Phys. Rev. Lett.}\ }\textbf {\bibinfo {volume} {106}},\ \bibinfo {pages} {236804} (\bibinfo {year} {2011})}\BibitemShut {NoStop}%
\bibitem [{\citenamefont {Sheng}\ \emph {et~al.}(2011)\citenamefont {Sheng}, \citenamefont {Gu}, \citenamefont {Sun},\ and\ \citenamefont {Sheng}}]{Sheng2011}%
  \BibitemOpen
  \bibfield  {author} {\bibinfo {author} {\bibfnamefont {D.~N.}\ \bibnamefont {Sheng}}, \bibinfo {author} {\bibfnamefont {Z.-C.}\ \bibnamefont {Gu}}, \bibinfo {author} {\bibfnamefont {K.}~\bibnamefont {Sun}},\ and\ \bibinfo {author} {\bibfnamefont {L.}~\bibnamefont {Sheng}},\ }\bibfield  {title} {\bibinfo {title} {Fractional quantum {H}all effect in the absence of {L}andau levels},\ }\href@noop {} {\bibfield  {journal} {\bibinfo  {journal} {Nat. Commun.}\ }\textbf {\bibinfo {volume} {2}},\ \bibinfo {pages} {389} (\bibinfo {year} {2011})}\BibitemShut {NoStop}%
\bibitem [{\citenamefont {Regnault}\ and\ \citenamefont {Bernevig}(2011)}]{RegnaultBernevig2011}%
  \BibitemOpen
  \bibfield  {author} {\bibinfo {author} {\bibfnamefont {N.}~\bibnamefont {Regnault}}\ and\ \bibinfo {author} {\bibfnamefont {B.~A.}\ \bibnamefont {Bernevig}},\ }\bibfield  {title} {\bibinfo {title} {Fractional {C}hern insulator},\ }\href@noop {} {\bibfield  {journal} {\bibinfo  {journal} {Phys. Rev. X}\ }\textbf {\bibinfo {volume} {1}},\ \bibinfo {pages} {021014} (\bibinfo {year} {2011})}\BibitemShut {NoStop}%
\bibitem [{\citenamefont {Bergholtz}\ and\ \citenamefont {Liu}(2013)}]{BergholtzLiu2013}%
  \BibitemOpen
  \bibfield  {author} {\bibinfo {author} {\bibfnamefont {E.~J.}\ \bibnamefont {Bergholtz}}\ and\ \bibinfo {author} {\bibfnamefont {Z.}~\bibnamefont {Liu}},\ }\bibfield  {title} {\bibinfo {title} {Topological flat band models and fractional {C}hern insulators},\ }\href@noop {} {\bibfield  {journal} {\bibinfo  {journal} {Int. J. Mod. Phys. B}\ }\textbf {\bibinfo {volume} {27}},\ \bibinfo {pages} {1330017} (\bibinfo {year} {2013})}\BibitemShut {NoStop}%
\bibitem [{\citenamefont {Parameswaran}\ \emph {et~al.}(2013)\citenamefont {Parameswaran}, \citenamefont {Roy},\ and\ \citenamefont {Sondhi}}]{ParameswaranRoySondhi2013}%
  \BibitemOpen
  \bibfield  {author} {\bibinfo {author} {\bibfnamefont {S.~A.}\ \bibnamefont {Parameswaran}}, \bibinfo {author} {\bibfnamefont {R.}~\bibnamefont {Roy}},\ and\ \bibinfo {author} {\bibfnamefont {S.~L.}\ \bibnamefont {Sondhi}},\ }\bibfield  {title} {\bibinfo {title} {Fractional quantum {H}all physics in topological flat bands},\ }\href@noop {} {\bibfield  {journal} {\bibinfo  {journal} {C. R. Physique}\ }\textbf {\bibinfo {volume} {14}},\ \bibinfo {pages} {816} (\bibinfo {year} {2013})}\BibitemShut {NoStop}%
\bibitem [{\citenamefont {Liu}\ and\ \citenamefont {Bergholtz}(2024)}]{LiuBergholtz2024}%
  \BibitemOpen
  \bibfield  {author} {\bibinfo {author} {\bibfnamefont {Z.}~\bibnamefont {Liu}}\ and\ \bibinfo {author} {\bibfnamefont {E.~J.}\ \bibnamefont {Bergholtz}},\ }\bibfield  {title} {\bibinfo {title} {Recent developments in fractional {C}hern insulators},\ }\href@noop {} {\bibfield  {journal} {\bibinfo  {journal} {Encyclopedia of Condensed Matter Physics (Second Edition)}\ ,\ \bibinfo {pages} {515}} (\bibinfo {year} {2024})}\BibitemShut {NoStop}%
\bibitem [{\citenamefont {Spanton}\ \emph {et~al.}(2018)\citenamefont {Spanton}, \citenamefont {Zibrov}, \citenamefont {Zhou}, \citenamefont {Taniguchi}, \citenamefont {Watanabe}, \citenamefont {Zaletel},\ and\ \citenamefont {Young}}]{Spanton2018}%
  \BibitemOpen
  \bibfield  {author} {\bibinfo {author} {\bibfnamefont {E.~M.}\ \bibnamefont {Spanton}}, \bibinfo {author} {\bibfnamefont {A.~A.}\ \bibnamefont {Zibrov}}, \bibinfo {author} {\bibfnamefont {H.}~\bibnamefont {Zhou}}, \bibinfo {author} {\bibfnamefont {T.}~\bibnamefont {Taniguchi}}, \bibinfo {author} {\bibfnamefont {K.}~\bibnamefont {Watanabe}}, \bibinfo {author} {\bibfnamefont {M.~P.}\ \bibnamefont {Zaletel}},\ and\ \bibinfo {author} {\bibfnamefont {A.~F.}\ \bibnamefont {Young}},\ }\bibfield  {title} {\bibinfo {title} {Observation of fractional {C}hern insulators in a van der {W}aals heterostructure},\ }\href@noop {} {\bibfield  {journal} {\bibinfo  {journal} {Science}\ }\textbf {\bibinfo {volume} {360}},\ \bibinfo {pages} {62} (\bibinfo {year} {2018})}\BibitemShut {NoStop}%
\bibitem [{\citenamefont {Xie}\ \emph {et~al.}(2021)\citenamefont {Xie}, \citenamefont {Pierce}, \citenamefont {Park}, \citenamefont {Parker}, \citenamefont {Khalaf}, \citenamefont {Ledwith}, \citenamefont {Cao}, \citenamefont {Lee}, \citenamefont {Chen}, \citenamefont {Forrester}, \citenamefont {Watanabe}, \citenamefont {Taniguchi}, \citenamefont {Vishwanath}, \citenamefont {Jarillo-Herrero},\ and\ \citenamefont {Yacoby}}]{Xie2021}%
  \BibitemOpen
  \bibfield  {author} {\bibinfo {author} {\bibfnamefont {Y.}~\bibnamefont {Xie}}, \bibinfo {author} {\bibfnamefont {A.~T.}\ \bibnamefont {Pierce}}, \bibinfo {author} {\bibfnamefont {J.~M.}\ \bibnamefont {Park}}, \bibinfo {author} {\bibfnamefont {D.~E.}\ \bibnamefont {Parker}}, \bibinfo {author} {\bibfnamefont {E.}~\bibnamefont {Khalaf}}, \bibinfo {author} {\bibfnamefont {P.}~\bibnamefont {Ledwith}}, \bibinfo {author} {\bibfnamefont {Y.}~\bibnamefont {Cao}}, \bibinfo {author} {\bibfnamefont {S.~H.}\ \bibnamefont {Lee}}, \bibinfo {author} {\bibfnamefont {S.}~\bibnamefont {Chen}}, \bibinfo {author} {\bibfnamefont {P.~R.}\ \bibnamefont {Forrester}}, \bibinfo {author} {\bibfnamefont {K.}~\bibnamefont {Watanabe}}, \bibinfo {author} {\bibfnamefont {T.}~\bibnamefont {Taniguchi}}, \bibinfo {author} {\bibfnamefont {A.}~\bibnamefont {Vishwanath}}, \bibinfo {author} {\bibfnamefont {P.}~\bibnamefont {Jarillo-Herrero}},\ and\ \bibinfo {author} {\bibfnamefont {A.}~\bibnamefont {Yacoby}},\ }\bibfield  {title} {\bibinfo {title} {Fractional {C}hern insulators in magic-angle twisted bilayer graphene},\ }\href@noop {} {\bibfield  {journal} {\bibinfo  {journal} {Nature}\ }\textbf {\bibinfo {volume} {600}},\ \bibinfo {pages} {439} (\bibinfo {year} {2021})}\BibitemShut {NoStop}%
\bibitem [{\citenamefont {Cai}\ \emph {et~al.}(2023)\citenamefont {Cai}, \citenamefont {Anderson}, \citenamefont {Wang}, \citenamefont {Zhang}, \citenamefont {Liu}, \citenamefont {Holtzmann}, \citenamefont {Zhang}, \citenamefont {Fan}, \citenamefont {Taniguchi}, \citenamefont {Watanabe}, \citenamefont {Ran}, \citenamefont {Cao}, \citenamefont {Fu}, \citenamefont {Xiao}, \citenamefont {Yao},\ and\ \citenamefont {Xu}}]{Cai2023}%
  \BibitemOpen
  \bibfield  {author} {\bibinfo {author} {\bibfnamefont {J.}~\bibnamefont {Cai}}, \bibinfo {author} {\bibfnamefont {E.}~\bibnamefont {Anderson}}, \bibinfo {author} {\bibfnamefont {C.}~\bibnamefont {Wang}}, \bibinfo {author} {\bibfnamefont {X.}~\bibnamefont {Zhang}}, \bibinfo {author} {\bibfnamefont {X.}~\bibnamefont {Liu}}, \bibinfo {author} {\bibfnamefont {W.}~\bibnamefont {Holtzmann}}, \bibinfo {author} {\bibfnamefont {Y.}~\bibnamefont {Zhang}}, \bibinfo {author} {\bibfnamefont {F.}~\bibnamefont {Fan}}, \bibinfo {author} {\bibfnamefont {T.}~\bibnamefont {Taniguchi}}, \bibinfo {author} {\bibfnamefont {K.}~\bibnamefont {Watanabe}}, \bibinfo {author} {\bibfnamefont {Y.}~\bibnamefont {Ran}}, \bibinfo {author} {\bibfnamefont {T.}~\bibnamefont {Cao}}, \bibinfo {author} {\bibfnamefont {L.}~\bibnamefont {Fu}}, \bibinfo {author} {\bibfnamefont {D.}~\bibnamefont {Xiao}}, \bibinfo {author} {\bibfnamefont {W.}~\bibnamefont {Yao}},\ and\ \bibinfo {author} {\bibfnamefont {X.}~\bibnamefont {Xu}},\ }\bibfield  {title} {\bibinfo {title} {Signatures of fractional quantum anomalous {H}all states in twisted {M}o{T}e$_2$},\ }\href@noop {} {\bibfield  {journal} {\bibinfo  {journal} {Nature}\ }\textbf {\bibinfo {volume} {622}},\ \bibinfo {pages} {63} (\bibinfo {year} {2023})}\BibitemShut {NoStop}%
\bibitem [{\citenamefont {Zeng}\ \emph {et~al.}(2023)\citenamefont {Zeng}, \citenamefont {Xia}, \citenamefont {Kang}, \citenamefont {Zhu}, \citenamefont {Kn{\"u}ppel}, \citenamefont {Vaswani}, \citenamefont {Watanabe}, \citenamefont {Taniguchi}, \citenamefont {Mak},\ and\ \citenamefont {Shan}}]{Zeng2023}%
  \BibitemOpen
  \bibfield  {author} {\bibinfo {author} {\bibfnamefont {Y.}~\bibnamefont {Zeng}}, \bibinfo {author} {\bibfnamefont {Z.}~\bibnamefont {Xia}}, \bibinfo {author} {\bibfnamefont {K.}~\bibnamefont {Kang}}, \bibinfo {author} {\bibfnamefont {J.}~\bibnamefont {Zhu}}, \bibinfo {author} {\bibfnamefont {P.}~\bibnamefont {Kn{\"u}ppel}}, \bibinfo {author} {\bibfnamefont {C.}~\bibnamefont {Vaswani}}, \bibinfo {author} {\bibfnamefont {K.}~\bibnamefont {Watanabe}}, \bibinfo {author} {\bibfnamefont {T.}~\bibnamefont {Taniguchi}}, \bibinfo {author} {\bibfnamefont {K.~F.}\ \bibnamefont {Mak}},\ and\ \bibinfo {author} {\bibfnamefont {J.}~\bibnamefont {Shan}},\ }\bibfield  {title} {\bibinfo {title} {Thermodynamic evidence of fractional {C}hern insulator in moir\'e {M}o{T}e$_2$},\ }\href@noop {} {\bibfield  {journal} {\bibinfo  {journal} {Nature}\ }\textbf {\bibinfo {volume} {622}},\ \bibinfo {pages} {69} (\bibinfo {year} {2023})}\BibitemShut {NoStop}%
\bibitem [{\citenamefont {Park}\ \emph {et~al.}(2023)\citenamefont {Park}, \citenamefont {Cai}, \citenamefont {Anderson}, \citenamefont {Zhang}, \citenamefont {Zhu}, \citenamefont {Liu}, \citenamefont {Wang}, \citenamefont {Holtzmann}, \citenamefont {Hu}, \citenamefont {Liu}, \citenamefont {Taniguchi}, \citenamefont {Watanabe}, \citenamefont {Chu}, \citenamefont {Cao}, \citenamefont {Fu}, \citenamefont {Yao}, \citenamefont {Chang}, \citenamefont {Cobden}, \citenamefont {Xiao},\ and\ \citenamefont {Xu}}]{Park2023}%
  \BibitemOpen
  \bibfield  {author} {\bibinfo {author} {\bibfnamefont {H.}~\bibnamefont {Park}}, \bibinfo {author} {\bibfnamefont {J.}~\bibnamefont {Cai}}, \bibinfo {author} {\bibfnamefont {E.}~\bibnamefont {Anderson}}, \bibinfo {author} {\bibfnamefont {Y.}~\bibnamefont {Zhang}}, \bibinfo {author} {\bibfnamefont {J.}~\bibnamefont {Zhu}}, \bibinfo {author} {\bibfnamefont {X.}~\bibnamefont {Liu}}, \bibinfo {author} {\bibfnamefont {C.}~\bibnamefont {Wang}}, \bibinfo {author} {\bibfnamefont {W.}~\bibnamefont {Holtzmann}}, \bibinfo {author} {\bibfnamefont {C.}~\bibnamefont {Hu}}, \bibinfo {author} {\bibfnamefont {Z.}~\bibnamefont {Liu}}, \bibinfo {author} {\bibfnamefont {T.}~\bibnamefont {Taniguchi}}, \bibinfo {author} {\bibfnamefont {K.}~\bibnamefont {Watanabe}}, \bibinfo {author} {\bibfnamefont {J.-H.}\ \bibnamefont {Chu}}, \bibinfo {author} {\bibfnamefont {T.}~\bibnamefont {Cao}}, \bibinfo {author} {\bibfnamefont {L.}~\bibnamefont {Fu}}, \bibinfo {author} {\bibfnamefont {W.}~\bibnamefont {Yao}}, \bibinfo {author} {\bibfnamefont {C.-Z.}\ \bibnamefont {Chang}}, \bibinfo {author} {\bibfnamefont {D.}~\bibnamefont {Cobden}}, \bibinfo {author} {\bibfnamefont {D.}~\bibnamefont {Xiao}},\ and\ \bibinfo {author} {\bibfnamefont {X.}~\bibnamefont {Xu}},\ }\bibfield  {title} {\bibinfo {title} {Observation of fractionally quantized anomalous {H}all effect},\ }\href@noop {} {\bibfield  {journal} {\bibinfo  {journal} {Nature}\ }\textbf {\bibinfo {volume} {622}},\ \bibinfo {pages} {74} (\bibinfo {year} {2023})}\BibitemShut {NoStop}%
\bibitem [{\citenamefont {Xu}\ \emph {et~al.}(2023)\citenamefont {Xu}, \citenamefont {Sun}, \citenamefont {Jia}, \citenamefont {Liu}, \citenamefont {Xu}, \citenamefont {Li}, \citenamefont {Gu}, \citenamefont {Watanabe}, \citenamefont {Taniguchi}, \citenamefont {Tong}, \citenamefont {Jia}, \citenamefont {Shi}, \citenamefont {Jiang}, \citenamefont {Zhang}, \citenamefont {Liu},\ and\ \citenamefont {Li}}]{Xu2023}%
  \BibitemOpen
  \bibfield  {author} {\bibinfo {author} {\bibfnamefont {F.}~\bibnamefont {Xu}}, \bibinfo {author} {\bibfnamefont {Z.}~\bibnamefont {Sun}}, \bibinfo {author} {\bibfnamefont {T.}~\bibnamefont {Jia}}, \bibinfo {author} {\bibfnamefont {C.}~\bibnamefont {Liu}}, \bibinfo {author} {\bibfnamefont {C.}~\bibnamefont {Xu}}, \bibinfo {author} {\bibfnamefont {C.}~\bibnamefont {Li}}, \bibinfo {author} {\bibfnamefont {Y.}~\bibnamefont {Gu}}, \bibinfo {author} {\bibfnamefont {K.}~\bibnamefont {Watanabe}}, \bibinfo {author} {\bibfnamefont {T.}~\bibnamefont {Taniguchi}}, \bibinfo {author} {\bibfnamefont {B.}~\bibnamefont {Tong}}, \bibinfo {author} {\bibfnamefont {J.}~\bibnamefont {Jia}}, \bibinfo {author} {\bibfnamefont {Z.}~\bibnamefont {Shi}}, \bibinfo {author} {\bibfnamefont {S.}~\bibnamefont {Jiang}}, \bibinfo {author} {\bibfnamefont {Y.}~\bibnamefont {Zhang}}, \bibinfo {author} {\bibfnamefont {X.}~\bibnamefont {Liu}},\ and\ \bibinfo {author} {\bibfnamefont {T.}~\bibnamefont {Li}},\ }\bibfield  {title} {\bibinfo {title} {Observation of integer and fractional quantum anomalous {H}all effects in twisted bilayer {M}o{T}e$_2$},\ }\href@noop {} {\bibfield  {journal} {\bibinfo  {journal} {Phys. Rev. X}\ }\textbf {\bibinfo {volume} {13}},\ \bibinfo {pages} {031037} (\bibinfo {year} {2023})}\BibitemShut {NoStop}%
\bibitem [{\citenamefont {Lu}\ \emph {et~al.}(2024)\citenamefont {Lu}, \citenamefont {Han}, \citenamefont {Yao}, \citenamefont {Reddy}, \citenamefont {Yang}, \citenamefont {Seo}, \citenamefont {Watanabe}, \citenamefont {Taniguchi}, \citenamefont {Fu},\ and\ \citenamefont {Ju}}]{Lu2024}%
  \BibitemOpen
  \bibfield  {author} {\bibinfo {author} {\bibfnamefont {Z.}~\bibnamefont {Lu}}, \bibinfo {author} {\bibfnamefont {T.}~\bibnamefont {Han}}, \bibinfo {author} {\bibfnamefont {Y.}~\bibnamefont {Yao}}, \bibinfo {author} {\bibfnamefont {A.~P.}\ \bibnamefont {Reddy}}, \bibinfo {author} {\bibfnamefont {J.}~\bibnamefont {Yang}}, \bibinfo {author} {\bibfnamefont {J.}~\bibnamefont {Seo}}, \bibinfo {author} {\bibfnamefont {K.}~\bibnamefont {Watanabe}}, \bibinfo {author} {\bibfnamefont {T.}~\bibnamefont {Taniguchi}}, \bibinfo {author} {\bibfnamefont {L.}~\bibnamefont {Fu}},\ and\ \bibinfo {author} {\bibfnamefont {L.}~\bibnamefont {Ju}},\ }\bibfield  {title} {\bibinfo {title} {Fractional quantum anomalous {H}all effect in multilayer graphene},\ }\href@noop {} {\bibfield  {journal} {\bibinfo  {journal} {Nature}\ }\textbf {\bibinfo {volume} {626}},\ \bibinfo {pages} {759} (\bibinfo {year} {2024})}\BibitemShut {NoStop}%
\bibitem [{\citenamefont {Provost}\ and\ \citenamefont {Vallee}(1980)}]{ProvostVallee1980}%
  \BibitemOpen
  \bibfield  {author} {\bibinfo {author} {\bibfnamefont {J.~P.}\ \bibnamefont {Provost}}\ and\ \bibinfo {author} {\bibfnamefont {G.}~\bibnamefont {Vallee}},\ }\bibfield  {title} {\bibinfo {title} {Riemannian structure on manifolds of quantum states},\ }\href@noop {} {\bibfield  {journal} {\bibinfo  {journal} {Commun. Math. Phys.}\ }\textbf {\bibinfo {volume} {76}},\ \bibinfo {pages} {289} (\bibinfo {year} {1980})}\BibitemShut {NoStop}%
\bibitem [{\citenamefont {Roy}(2014)}]{Roy2014}%
  \BibitemOpen
  \bibfield  {author} {\bibinfo {author} {\bibfnamefont {R.}~\bibnamefont {Roy}},\ }\bibfield  {title} {\bibinfo {title} {Band geometry of fractional topological insulators},\ }\href@noop {} {\bibfield  {journal} {\bibinfo  {journal} {Phys. Rev. B}\ }\textbf {\bibinfo {volume} {90}},\ \bibinfo {pages} {165139} (\bibinfo {year} {2014})}\BibitemShut {NoStop}%
\bibitem [{\citenamefont {Claassen}\ \emph {et~al.}(2015)\citenamefont {Claassen}, \citenamefont {Lee}, \citenamefont {Thomale}, \citenamefont {Qi},\ and\ \citenamefont {Devereaux}}]{Claassen2015}%
  \BibitemOpen
  \bibfield  {author} {\bibinfo {author} {\bibfnamefont {M.}~\bibnamefont {Claassen}}, \bibinfo {author} {\bibfnamefont {C.~H.}\ \bibnamefont {Lee}}, \bibinfo {author} {\bibfnamefont {R.}~\bibnamefont {Thomale}}, \bibinfo {author} {\bibfnamefont {X.-L.}\ \bibnamefont {Qi}},\ and\ \bibinfo {author} {\bibfnamefont {T.~P.}\ \bibnamefont {Devereaux}},\ }\bibfield  {title} {\bibinfo {title} {Position-momentum duality and fractional quantum {H}all effect in {C}hern insulators},\ }\href@noop {} {\bibfield  {journal} {\bibinfo  {journal} {Phys. Rev. Lett.}\ }\textbf {\bibinfo {volume} {114}},\ \bibinfo {pages} {236802} (\bibinfo {year} {2015})}\BibitemShut {NoStop}%
\bibitem [{\citenamefont {Jackson}\ \emph {et~al.}(2015)\citenamefont {Jackson}, \citenamefont {M{\"o}ller},\ and\ \citenamefont {Roy}}]{Jackson2015}%
  \BibitemOpen
  \bibfield  {author} {\bibinfo {author} {\bibfnamefont {T.~S.}\ \bibnamefont {Jackson}}, \bibinfo {author} {\bibfnamefont {G.}~\bibnamefont {M{\"o}ller}},\ and\ \bibinfo {author} {\bibfnamefont {R.}~\bibnamefont {Roy}},\ }\bibfield  {title} {\bibinfo {title} {Geometric stability of topological lattice phases},\ }\href@noop {} {\bibfield  {journal} {\bibinfo  {journal} {Nat. Commun.}\ }\textbf {\bibinfo {volume} {6}},\ \bibinfo {pages} {8629} (\bibinfo {year} {2015})}\BibitemShut {NoStop}%
\bibitem [{\citenamefont {Ledwith}\ \emph {et~al.}(2020)\citenamefont {Ledwith}, \citenamefont {Tarnopolsky}, \citenamefont {Khalaf},\ and\ \citenamefont {Vishwanath}}]{Ledwith2020}%
  \BibitemOpen
  \bibfield  {author} {\bibinfo {author} {\bibfnamefont {P.~J.}\ \bibnamefont {Ledwith}}, \bibinfo {author} {\bibfnamefont {G.}~\bibnamefont {Tarnopolsky}}, \bibinfo {author} {\bibfnamefont {E.}~\bibnamefont {Khalaf}},\ and\ \bibinfo {author} {\bibfnamefont {A.}~\bibnamefont {Vishwanath}},\ }\bibfield  {title} {\bibinfo {title} {Fractional {C}hern insulator states in twisted bilayer graphene: An analytical approach},\ }\href@noop {} {\bibfield  {journal} {\bibinfo  {journal} {Phys. Rev. Research}\ }\textbf {\bibinfo {volume} {2}},\ \bibinfo {pages} {023237} (\bibinfo {year} {2020})}\BibitemShut {NoStop}%
\bibitem [{\citenamefont {Wang}\ \emph {et~al.}(2021)\citenamefont {Wang}, \citenamefont {Cano}, \citenamefont {Millis}, \citenamefont {Liu},\ and\ \citenamefont {Yang}}]{WangCanoMillis2021}%
  \BibitemOpen
  \bibfield  {author} {\bibinfo {author} {\bibfnamefont {J.}~\bibnamefont {Wang}}, \bibinfo {author} {\bibfnamefont {J.}~\bibnamefont {Cano}}, \bibinfo {author} {\bibfnamefont {A.~J.}\ \bibnamefont {Millis}}, \bibinfo {author} {\bibfnamefont {Z.}~\bibnamefont {Liu}},\ and\ \bibinfo {author} {\bibfnamefont {B.}~\bibnamefont {Yang}},\ }\bibfield  {title} {\bibinfo {title} {Exact {L}andau level description of geometry and interaction in a flatband},\ }\href {https://doi.org/10.1103/PhysRevLett.127.246403} {\bibfield  {journal} {\bibinfo  {journal} {Phys. Rev. Lett.}\ }\textbf {\bibinfo {volume} {127}},\ \bibinfo {pages} {246403} (\bibinfo {year} {2021})}\BibitemShut {NoStop}%
\bibitem [{\citenamefont {Mera}\ and\ \citenamefont {Ozawa}(2021)}]{MeraOzawa2021Kahler}%
  \BibitemOpen
  \bibfield  {author} {\bibinfo {author} {\bibfnamefont {B.}~\bibnamefont {Mera}}\ and\ \bibinfo {author} {\bibfnamefont {T.}~\bibnamefont {Ozawa}},\ }\bibfield  {title} {\bibinfo {title} {{K}\"ahler geometry and {C}hern insulators: Relations between topology and the quantum metric},\ }\href@noop {} {\bibfield  {journal} {\bibinfo  {journal} {Phys. Rev. B}\ }\textbf {\bibinfo {volume} {104}},\ \bibinfo {pages} {045104} (\bibinfo {year} {2021})}\BibitemShut {NoStop}%
\bibitem [{\citenamefont {Ledwith}\ \emph {et~al.}(2023)\citenamefont {Ledwith}, \citenamefont {Vishwanath},\ and\ \citenamefont {Parker}}]{Ledwith2023}%
  \BibitemOpen
  \bibfield  {author} {\bibinfo {author} {\bibfnamefont {P.~J.}\ \bibnamefont {Ledwith}}, \bibinfo {author} {\bibfnamefont {A.}~\bibnamefont {Vishwanath}},\ and\ \bibinfo {author} {\bibfnamefont {D.~E.}\ \bibnamefont {Parker}},\ }\bibfield  {title} {\bibinfo {title} {Vortexability: A unifying criterion for ideal fractional chern insulators},\ }\href@noop {} {\bibfield  {journal} {\bibinfo  {journal} {Phys. Rev. B}\ }\textbf {\bibinfo {volume} {108}},\ \bibinfo {pages} {205144} (\bibinfo {year} {2023})}\BibitemShut {NoStop}%
\bibitem [{\citenamefont {Estienne}\ \emph {et~al.}(2023)\citenamefont {Estienne}, \citenamefont {Regnault},\ and\ \citenamefont {Cr{\'e}pel}}]{Estienne2023}%
  \BibitemOpen
  \bibfield  {author} {\bibinfo {author} {\bibfnamefont {B.}~\bibnamefont {Estienne}}, \bibinfo {author} {\bibfnamefont {N.}~\bibnamefont {Regnault}},\ and\ \bibinfo {author} {\bibfnamefont {V.}~\bibnamefont {Cr{\'e}pel}},\ }\bibfield  {title} {\bibinfo {title} {Ideal {C}hern bands as {L}andau levels in curved space},\ }\href@noop {} {\bibfield  {journal} {\bibinfo  {journal} {Phys. Rev. Research}\ }\textbf {\bibinfo {volume} {5}},\ \bibinfo {pages} {L032048} (\bibinfo {year} {2023})}\BibitemShut {NoStop}%
\bibitem [{\citenamefont {Parker}\ \emph {et~al.}(2026)\citenamefont {Parker}, \citenamefont {Ledwith}, \citenamefont {Khalaf}, \citenamefont {Soejima}, \citenamefont {Hauschild}, \citenamefont {Xie}, \citenamefont {Pierce}, \citenamefont {Zaletel}, \citenamefont {Yacoby},\ and\ \citenamefont {Vishwanath}}]{Parker2026}%
  \BibitemOpen
  \bibfield  {author} {\bibinfo {author} {\bibfnamefont {D.}~\bibnamefont {Parker}}, \bibinfo {author} {\bibfnamefont {P.}~\bibnamefont {Ledwith}}, \bibinfo {author} {\bibfnamefont {E.}~\bibnamefont {Khalaf}}, \bibinfo {author} {\bibfnamefont {T.}~\bibnamefont {Soejima}}, \bibinfo {author} {\bibfnamefont {J.}~\bibnamefont {Hauschild}}, \bibinfo {author} {\bibfnamefont {Y.}~\bibnamefont {Xie}}, \bibinfo {author} {\bibfnamefont {A.}~\bibnamefont {Pierce}}, \bibinfo {author} {\bibfnamefont {M.~P.}\ \bibnamefont {Zaletel}}, \bibinfo {author} {\bibfnamefont {A.}~\bibnamefont {Yacoby}},\ and\ \bibinfo {author} {\bibfnamefont {A.}~\bibnamefont {Vishwanath}},\ }\bibfield  {title} {\bibinfo {title} {Field-tuned and zero-field fractional {C}hern insulators in twisted bilayer graphene},\ }\href@noop {} {\bibfield  {journal} {\bibinfo  {journal} {Phys. Rev. B}\ }\textbf {\bibinfo {volume} {114}},\ \bibinfo {pages} {295104} (\bibinfo {year} {2026})}\BibitemShut {NoStop}%
\bibitem [{\citenamefont {Abouelkomsan}\ \emph {et~al.}(2023)\citenamefont {Abouelkomsan}, \citenamefont {Yang},\ and\ \citenamefont {Bergholtz}}]{Abouelkomsan2023}%
  \BibitemOpen
  \bibfield  {author} {\bibinfo {author} {\bibfnamefont {A.}~\bibnamefont {Abouelkomsan}}, \bibinfo {author} {\bibfnamefont {K.}~\bibnamefont {Yang}},\ and\ \bibinfo {author} {\bibfnamefont {E.~J.}\ \bibnamefont {Bergholtz}},\ }\bibfield  {title} {\bibinfo {title} {Quantum metric induced phases in moir\'e materials},\ }\href {https://doi.org/10.1103/PhysRevResearch.5.L012015} {\bibfield  {journal} {\bibinfo  {journal} {Phys. Rev. Research}\ }\textbf {\bibinfo {volume} {5}},\ \bibinfo {pages} {L012015} (\bibinfo {year} {2023})}\BibitemShut {NoStop}%
\bibitem [{\citenamefont {Reddy}\ \emph {et~al.}(2023)\citenamefont {Reddy}, \citenamefont {Alsallom}, \citenamefont {Zhang}, \citenamefont {Devakul},\ and\ \citenamefont {Fu}}]{Reddy2023}%
  \BibitemOpen
  \bibfield  {author} {\bibinfo {author} {\bibfnamefont {A.~P.}\ \bibnamefont {Reddy}}, \bibinfo {author} {\bibfnamefont {F.}~\bibnamefont {Alsallom}}, \bibinfo {author} {\bibfnamefont {Y.}~\bibnamefont {Zhang}}, \bibinfo {author} {\bibfnamefont {T.}~\bibnamefont {Devakul}},\ and\ \bibinfo {author} {\bibfnamefont {L.}~\bibnamefont {Fu}},\ }\bibfield  {title} {\bibinfo {title} {Fractional quantum anomalous {H}all states in twisted bilayer {MoTe}$_2$ and {WSe}$_2$},\ }\href@noop {} {\bibfield  {journal} {\bibinfo  {journal} {Phys. Rev. B}\ }\textbf {\bibinfo {volume} {108}},\ \bibinfo {pages} {085117} (\bibinfo {year} {2023})}\BibitemShut {NoStop}%
\bibitem [{\citenamefont {Dong}\ \emph {et~al.}(2023)\citenamefont {Dong}, \citenamefont {Wang}, \citenamefont {Ledwith}, \citenamefont {Vishwanath},\ and\ \citenamefont {Parker}}]{Dong2023}%
  \BibitemOpen
  \bibfield  {author} {\bibinfo {author} {\bibfnamefont {J.}~\bibnamefont {Dong}}, \bibinfo {author} {\bibfnamefont {J.}~\bibnamefont {Wang}}, \bibinfo {author} {\bibfnamefont {P.~J.}\ \bibnamefont {Ledwith}}, \bibinfo {author} {\bibfnamefont {A.}~\bibnamefont {Vishwanath}},\ and\ \bibinfo {author} {\bibfnamefont {D.~E.}\ \bibnamefont {Parker}},\ }\bibfield  {title} {\bibinfo {title} {Composite {F}ermi liquid at zero magnetic field in twisted {MoTe}$_2$},\ }\href@noop {} {\bibfield  {journal} {\bibinfo  {journal} {Phys. Rev. Lett.}\ }\textbf {\bibinfo {volume} {131}},\ \bibinfo {pages} {136502} (\bibinfo {year} {2023})}\BibitemShut {NoStop}%
\bibitem [{\citenamefont {Morales-Dur{\'a}n}\ \emph {et~al.}(2024)\citenamefont {Morales-Dur{\'a}n}, \citenamefont {Wei}, \citenamefont {Shi},\ and\ \citenamefont {MacDonald}}]{MoralesDuran2024}%
  \BibitemOpen
  \bibfield  {author} {\bibinfo {author} {\bibfnamefont {N.}~\bibnamefont {Morales-Dur{\'a}n}}, \bibinfo {author} {\bibfnamefont {N.}~\bibnamefont {Wei}}, \bibinfo {author} {\bibfnamefont {J.}~\bibnamefont {Shi}},\ and\ \bibinfo {author} {\bibfnamefont {A.~H.}\ \bibnamefont {MacDonald}},\ }\bibfield  {title} {\bibinfo {title} {Magic angles and fractional {C}hern insulators in twisted homobilayer transition metal dichalcogenides},\ }\href@noop {} {\bibfield  {journal} {\bibinfo  {journal} {Phys. Rev. Lett.}\ }\textbf {\bibinfo {volume} {132}},\ \bibinfo {pages} {096602} (\bibinfo {year} {2024})}\BibitemShut {NoStop}%
\bibitem [{\citenamefont {Calabi}(1953)}]{Calabi1953}%
  \BibitemOpen
  \bibfield  {author} {\bibinfo {author} {\bibfnamefont {E.}~\bibnamefont {Calabi}},\ }\bibfield  {title} {\bibinfo {title} {Isometric imbedding of complex manifolds},\ }\href@noop {} {\bibfield  {journal} {\bibinfo  {journal} {Ann. of Math.}\ }\textbf {\bibinfo {volume} {58}},\ \bibinfo {pages} {1} (\bibinfo {year} {1953})}\BibitemShut {NoStop}%
\bibitem [{\citenamefont {Avdoshkin}\ and\ \citenamefont {Popov}(2023)}]{Avdoshkin2022}%
  \BibitemOpen
  \bibfield  {author} {\bibinfo {author} {\bibfnamefont {A.}~\bibnamefont {Avdoshkin}}\ and\ \bibinfo {author} {\bibfnamefont {F.~K.}\ \bibnamefont {Popov}},\ }\bibfield  {title} {\bibinfo {title} {Extrinsic geometry of quantum states},\ }\href {https://doi.org/10.1103/PhysRevB.107.245136} {\bibfield  {journal} {\bibinfo  {journal} {Phys. Rev. B}\ }\textbf {\bibinfo {volume} {107}},\ \bibinfo {pages} {245136} (\bibinfo {year} {2023})},\ \Eprint {https://arxiv.org/abs/2205.15353} {arXiv:2205.15353 [quant-ph]} \BibitemShut {NoStop}%
\bibitem [{\citenamefont {Verma}\ \emph {et~al.}(2026)\citenamefont {Verma}, \citenamefont {Moll}, \citenamefont {Holder},\ and\ \citenamefont {Queiroz}}]{HiddenScales2025}%
  \BibitemOpen
  \bibfield  {author} {\bibinfo {author} {\bibfnamefont {N.}~\bibnamefont {Verma}}, \bibinfo {author} {\bibfnamefont {P.~J.~W.}\ \bibnamefont {Moll}}, \bibinfo {author} {\bibfnamefont {T.}~\bibnamefont {Holder}},\ and\ \bibinfo {author} {\bibfnamefont {R.}~\bibnamefont {Queiroz}},\ }\bibfield  {title} {\bibinfo {title} {Quantum geometry and the hidden scales in materials},\ }\href {https://doi.org/10.1038/s42254-026-00923-y} {\bibfield  {journal} {\bibinfo  {journal} {Nat. Rev. Phys.}\ }\textbf {\bibinfo {volume} {8}},\ \bibinfo {pages} {226} (\bibinfo {year} {2026})}\BibitemShut {NoStop}%
\bibitem [{\citenamefont {Wang}\ and\ \citenamefont {Simon}(2025)}]{WangSimon2024}%
  \BibitemOpen
  \bibfield  {author} {\bibinfo {author} {\bibfnamefont {Z.}~\bibnamefont {Wang}}\ and\ \bibinfo {author} {\bibfnamefont {S.~H.}\ \bibnamefont {Simon}},\ }\bibfield  {title} {\bibinfo {title} {A closed band-projected density algebra must be {G}irvin--{M}ac{D}onald--{P}latzman},\ }\href {https://doi.org/10.1103/PhysRevLett.134.136502} {\bibfield  {journal} {\bibinfo  {journal} {Phys. Rev. Lett.}\ }\textbf {\bibinfo {volume} {134}},\ \bibinfo {pages} {136502} (\bibinfo {year} {2025})}\BibitemShut {NoStop}%
\bibitem [{\citenamefont {Liu}\ \emph {et~al.}(2025)\citenamefont {Liu}, \citenamefont {Mera}, \citenamefont {Fujimoto}, \citenamefont {Ozawa},\ and\ \citenamefont {Wang}}]{LiuGeneralized2025}%
  \BibitemOpen
  \bibfield  {author} {\bibinfo {author} {\bibfnamefont {Z.}~\bibnamefont {Liu}}, \bibinfo {author} {\bibfnamefont {B.}~\bibnamefont {Mera}}, \bibinfo {author} {\bibfnamefont {M.}~\bibnamefont {Fujimoto}}, \bibinfo {author} {\bibfnamefont {T.}~\bibnamefont {Ozawa}},\ and\ \bibinfo {author} {\bibfnamefont {J.}~\bibnamefont {Wang}},\ }\bibfield  {title} {\bibinfo {title} {Theory of generalized {L}andau levels and its implications for non-{A}belian states},\ }\href {https://doi.org/10.1103/1zg9-qbd6} {\bibfield  {journal} {\bibinfo  {journal} {Phys. Rev. X}\ }\textbf {\bibinfo {volume} {15}},\ \bibinfo {pages} {031019} (\bibinfo {year} {2025})}\BibitemShut {NoStop}%
\bibitem [{\citenamefont {Hu}\ \emph {et~al.}(2026)\citenamefont {Hu}, \citenamefont {Ran},\ and\ \citenamefont {Xiao}}]{Hu2026}%
  \BibitemOpen
  \bibfield  {author} {\bibinfo {author} {\bibfnamefont {X.}~\bibnamefont {Hu}}, \bibinfo {author} {\bibfnamefont {Y.}~\bibnamefont {Ran}},\ and\ \bibinfo {author} {\bibfnamefont {D.}~\bibnamefont {Xiao}},\ }\bibfield  {title} {\bibinfo {title} {Composite fermion theory of fractional {C}hern insulator stability},\ }\href {https://doi.org/10.1103/shrz-b692} {\bibfield  {journal} {\bibinfo  {journal} {Phys. Rev. Lett.}\ }\textbf {\bibinfo {volume} {136}},\ \bibinfo {pages} {066504} (\bibinfo {year} {2026})},\ \Eprint {https://arxiv.org/abs/2508.03915} {arXiv:2508.03915 [cond-mat.str-el]} \BibitemShut {NoStop}%
\bibitem [{SM()}]{SM}%
  \BibitemOpen
  \href@noop {} {}\bibinfo {note} {See Supplemental Material below for the construction, the diagnostic thresholds, further $N=12$ tests, the $N=8$ and $N=10$ phase diagrams, other torus shapes and interactions, and the defect conventions used for the material values}\BibitemShut {NoStop}%
\bibitem [{\citenamefont {Emanuel}\ \emph {et~al.}(2025)\citenamefont {Emanuel}, \citenamefont {Keselman},\ and\ \citenamefont {Oreg}}]{Emanuel2025}%
  \BibitemOpen
  \bibfield  {author} {\bibinfo {author} {\bibfnamefont {P.}~\bibnamefont {Emanuel}}, \bibinfo {author} {\bibfnamefont {A.}~\bibnamefont {Keselman}},\ and\ \bibinfo {author} {\bibfnamefont {Y.}~\bibnamefont {Oreg}},\ }\bibfield  {title} {\bibinfo {title} {Unifying framework for fractional {C}hern insulator stabilization},\ }\href {https://doi.org/10.1103/9hpw-kz7g} {\bibfield  {journal} {\bibinfo  {journal} {Phys. Rev. B}\ }\textbf {\bibinfo {volume} {112}},\ \bibinfo {pages} {235133} (\bibinfo {year} {2025})},\ \Eprint {https://arxiv.org/abs/2505.07950} {arXiv:2505.07950 [cond-mat.str-el]} \BibitemShut {NoStop}%
\bibitem [{\citenamefont {Zhang}\ \emph {et~al.}(2025)\citenamefont {Zhang}, \citenamefont {Sarkar}, \citenamefont {Wan}, \citenamefont {Parker}, \citenamefont {Lin},\ and\ \citenamefont {Sun}}]{ZhangSarkar2025}%
  \BibitemOpen
  \bibfield  {author} {\bibinfo {author} {\bibfnamefont {Y.}~\bibnamefont {Zhang}}, \bibinfo {author} {\bibfnamefont {S.}~\bibnamefont {Sarkar}}, \bibinfo {author} {\bibfnamefont {X.}~\bibnamefont {Wan}}, \bibinfo {author} {\bibfnamefont {D.~E.}\ \bibnamefont {Parker}}, \bibinfo {author} {\bibfnamefont {S.-Z.}\ \bibnamefont {Lin}},\ and\ \bibinfo {author} {\bibfnamefont {K.}~\bibnamefont {Sun}},\ }\href@noop {} {\bibinfo {title} {Beyond the lowest {L}andau level: Unlocking more robust fractional states using flat {C}hern bands with higher vortexability}},\ \bibinfo {howpublished} {arXiv:2510.22831} (\bibinfo {year} {2025})\BibitemShut {NoStop}%
\bibitem [{\citenamefont {Zou}\ \emph {et~al.}(2026)\citenamefont {Zou}, \citenamefont {Zhang}, \citenamefont {Sarkar}, \citenamefont {Lin}, \citenamefont {MacDonald},\ and\ \citenamefont {Sun}}]{Zou2026}%
  \BibitemOpen
  \bibfield  {author} {\bibinfo {author} {\bibfnamefont {B.}~\bibnamefont {Zou}}, \bibinfo {author} {\bibfnamefont {Y.}~\bibnamefont {Zhang}}, \bibinfo {author} {\bibfnamefont {S.}~\bibnamefont {Sarkar}}, \bibinfo {author} {\bibfnamefont {S.-Z.}\ \bibnamefont {Lin}}, \bibinfo {author} {\bibfnamefont {A.~H.}\ \bibnamefont {MacDonald}},\ and\ \bibinfo {author} {\bibfnamefont {K.}~\bibnamefont {Sun}},\ }\href@noop {} {\bibinfo {title} {Interlayer exciton condensate stiffness is non-monotonic in quantum metric}},\ \bibinfo {howpublished} {arXiv:2609.04729} (\bibinfo {year} {2026})\BibitemShut {NoStop}%
\bibitem [{\citenamefont {Sharma}\ \emph {et~al.}(2024)\citenamefont {Sharma}, \citenamefont {Peng},\ and\ \citenamefont {Sheng}}]{Sharma2024}%
  \BibitemOpen
  \bibfield  {author} {\bibinfo {author} {\bibfnamefont {P.}~\bibnamefont {Sharma}}, \bibinfo {author} {\bibfnamefont {Y.}~\bibnamefont {Peng}},\ and\ \bibinfo {author} {\bibfnamefont {D.~N.}\ \bibnamefont {Sheng}},\ }\bibfield  {title} {\bibinfo {title} {Topological quantum phase transitions driven by a displacement field in the twisted {MoTe}$_2$ bilayers},\ }\href@noop {} {\bibfield  {journal} {\bibinfo  {journal} {Phys. Rev. B}\ }\textbf {\bibinfo {volume} {110}},\ \bibinfo {pages} {125142} (\bibinfo {year} {2024})}\BibitemShut {NoStop}%
\bibitem [{\citenamefont {Bernevig}\ and\ \citenamefont {Regnault}(2012)}]{BernevigRegnault2012}%
  \BibitemOpen
  \bibfield  {author} {\bibinfo {author} {\bibfnamefont {B.~A.}\ \bibnamefont {Bernevig}}\ and\ \bibinfo {author} {\bibfnamefont {N.}~\bibnamefont {Regnault}},\ }\bibfield  {title} {\bibinfo {title} {Emergent many-body translational symmetries of {A}belian and non-{A}belian fractionally filled topological insulators},\ }\href@noop {} {\bibfield  {journal} {\bibinfo  {journal} {Phys. Rev. B}\ }\textbf {\bibinfo {volume} {85}},\ \bibinfo {pages} {075128} (\bibinfo {year} {2012})}\BibitemShut {NoStop}%
\bibitem [{\citenamefont {Li}\ and\ \citenamefont {Haldane}(2008)}]{LiHaldane2008}%
  \BibitemOpen
  \bibfield  {author} {\bibinfo {author} {\bibfnamefont {H.}~\bibnamefont {Li}}\ and\ \bibinfo {author} {\bibfnamefont {F.~D.~M.}\ \bibnamefont {Haldane}},\ }\bibfield  {title} {\bibinfo {title} {Entanglement spectrum as a generalization of entanglement entropy},\ }\href@noop {} {\bibfield  {journal} {\bibinfo  {journal} {Phys. Rev. Lett.}\ }\textbf {\bibinfo {volume} {101}},\ \bibinfo {pages} {010504} (\bibinfo {year} {2008})}\BibitemShut {NoStop}%
\bibitem [{\citenamefont {Sterdyniak}\ \emph {et~al.}(2011)\citenamefont {Sterdyniak}, \citenamefont {Regnault},\ and\ \citenamefont {Bernevig}}]{Sterdyniak2011}%
  \BibitemOpen
  \bibfield  {author} {\bibinfo {author} {\bibfnamefont {A.}~\bibnamefont {Sterdyniak}}, \bibinfo {author} {\bibfnamefont {N.}~\bibnamefont {Regnault}},\ and\ \bibinfo {author} {\bibfnamefont {B.~A.}\ \bibnamefont {Bernevig}},\ }\bibfield  {title} {\bibinfo {title} {Extracting excitations from model state entanglement},\ }\href@noop {} {\bibfield  {journal} {\bibinfo  {journal} {Phys. Rev. Lett.}\ }\textbf {\bibinfo {volume} {106}},\ \bibinfo {pages} {100405} (\bibinfo {year} {2011})}\BibitemShut {NoStop}%
\bibitem [{\citenamefont {Niu}\ \emph {et~al.}(1985)\citenamefont {Niu}, \citenamefont {Thouless},\ and\ \citenamefont {Wu}}]{NiuThoulessWu1985}%
  \BibitemOpen
  \bibfield  {author} {\bibinfo {author} {\bibfnamefont {Q.}~\bibnamefont {Niu}}, \bibinfo {author} {\bibfnamefont {D.~J.}\ \bibnamefont {Thouless}},\ and\ \bibinfo {author} {\bibfnamefont {Y.-S.}\ \bibnamefont {Wu}},\ }\bibfield  {title} {\bibinfo {title} {Quantized {H}all conductance as a topological invariant},\ }\href@noop {} {\bibfield  {journal} {\bibinfo  {journal} {Phys. Rev. B}\ }\textbf {\bibinfo {volume} {31}},\ \bibinfo {pages} {3372} (\bibinfo {year} {1985})}\BibitemShut {NoStop}%
\bibitem [{\citenamefont {Liu}\ \emph {et~al.}(2013)\citenamefont {Liu}, \citenamefont {Repellin}, \citenamefont {Bernevig},\ and\ \citenamefont {Regnault}}]{LiuRepellin2012}%
  \BibitemOpen
  \bibfield  {author} {\bibinfo {author} {\bibfnamefont {T.}~\bibnamefont {Liu}}, \bibinfo {author} {\bibfnamefont {C.}~\bibnamefont {Repellin}}, \bibinfo {author} {\bibfnamefont {B.~A.}\ \bibnamefont {Bernevig}},\ and\ \bibinfo {author} {\bibfnamefont {N.}~\bibnamefont {Regnault}},\ }\bibfield  {title} {\bibinfo {title} {Fractional {C}hern insulators beyond {L}aughlin states},\ }\href@noop {} {\bibfield  {journal} {\bibinfo  {journal} {Phys. Rev. B}\ }\textbf {\bibinfo {volume} {87}},\ \bibinfo {pages} {205136} (\bibinfo {year} {2013})}\BibitemShut {NoStop}%
\bibitem [{\citenamefont {Chen}\ and\ \citenamefont {Ran}(2026)}]{DataDeposit}%
  \BibitemOpen
  \bibfield  {author} {\bibinfo {author} {\bibfnamefont {Z.}~\bibnamefont {Chen}}\ and\ \bibinfo {author} {\bibfnamefont {S.}~\bibnamefont {Ran}},\ }\href@noop {} {\bibinfo {title} {Data and code for ``{T}he blind spot of quantum geometry in fractional {C}hern insulators''}},\ \bibinfo {howpublished} {Zenodo, \href{https://doi.org/10.5281/zenodo.25217777}{doi:10.5281/zenodo.25217777}} (\bibinfo {year} {2026})\BibitemShut {NoStop}%
\end{thebibliography}%


\begin{thebibliography}{10}%
\makeatletter
\providecommand \@ifxundefined [1]{%
 \@ifx{#1\undefined}
}%
\providecommand \@ifnum [1]{%
 \ifnum #1\expandafter \@firstoftwo
 \else \expandafter \@secondoftwo
 \fi
}%
\providecommand \@ifx [1]{%
 \ifx #1\expandafter \@firstoftwo
 \else \expandafter \@secondoftwo
 \fi
}%
\providecommand \natexlab [1]{#1}%
\providecommand \enquote  [1]{``#1''}%
\providecommand \bibnamefont  [1]{#1}%
\providecommand \bibfnamefont [1]{#1}%
\providecommand \citenamefont [1]{#1}%
\providecommand \href@noop [0]{\@secondoftwo}%
\providecommand \href [0]{\begingroup \@sanitize@url \@href}%
\providecommand \@href[1]{\@@startlink{#1}\@@href}%
\providecommand \@@href[1]{\endgroup#1\@@endlink}%
\providecommand \@sanitize@url [0]{\catcode `\\12\catcode `\$12\catcode `\&12\catcode `\#12\catcode `\^12\catcode `\_12\catcode `\%12\relax}%
\providecommand \@@startlink[1]{}%
\providecommand \@@endlink[0]{}%
\providecommand \url  [0]{\begingroup\@sanitize@url \@url }%
\providecommand \@url [1]{\endgroup\@href {#1}{\urlprefix }}%
\providecommand \urlprefix  [0]{URL }%
\providecommand \Eprint [0]{\href }%
\providecommand \doibase [0]{https://doi.org/}%
\providecommand \selectlanguage [0]{\@gobble}%
\providecommand \bibinfo  [0]{\@secondoftwo}%
\providecommand \bibfield  [0]{\@secondoftwo}%
\providecommand \translation [1]{[#1]}%
\providecommand \BibitemOpen [0]{}%
\providecommand \bibitemStop [0]{}%
\providecommand \bibitemNoStop [0]{.\EOS\space}%
\providecommand \EOS [0]{\spacefactor3000\relax}%
\providecommand \BibitemShut  [1]{\csname bibitem#1\endcsname}%
\let\auto@bib@innerbib\@empty
\bibitem [{\citenamefont {Chen}\ and\ \citenamefont {Ran}(2026)}]{SM-DataDeposit}%
  \BibitemOpen
  \bibfield  {author} {\bibinfo {author} {\bibfnamefont {Z.}~\bibnamefont {Chen}}\ and\ \bibinfo {author} {\bibfnamefont {S.}~\bibnamefont {Ran}},\ }\href@noop {} {\bibinfo {title} {Data and code for ``{T}he blind spot of quantum geometry in fractional {C}hern insulators''}},\ \bibinfo {howpublished} {Zenodo, \href{https://doi.org/10.5281/zenodo.25217777}{doi:10.5281/zenodo.25217777}} (\bibinfo {year} {2026})\BibitemShut {NoStop}%
\bibitem [{\citenamefont {Sun}\ \emph {et~al.}(2011)\citenamefont {Sun}, \citenamefont {Gu}, \citenamefont {Katsura},\ and\ \citenamefont {Das~Sarma}}]{SM-Sun2011}%
  \BibitemOpen
  \bibfield  {author} {\bibinfo {author} {\bibfnamefont {K.}~\bibnamefont {Sun}}, \bibinfo {author} {\bibfnamefont {Z.}~\bibnamefont {Gu}}, \bibinfo {author} {\bibfnamefont {H.}~\bibnamefont {Katsura}},\ and\ \bibinfo {author} {\bibfnamefont {S.}~\bibnamefont {Das~Sarma}},\ }\bibfield  {title} {\bibinfo {title} {Nearly flatbands with nontrivial topology},\ }\href@noop {} {\bibfield  {journal} {\bibinfo  {journal} {Phys. Rev. Lett.}\ }\textbf {\bibinfo {volume} {106}},\ \bibinfo {pages} {236803} (\bibinfo {year} {2011})}\BibitemShut {NoStop}%
\bibitem [{\citenamefont {Bernevig}\ and\ \citenamefont {Regnault}(2012)}]{SM-BernevigRegnault2012}%
  \BibitemOpen
  \bibfield  {author} {\bibinfo {author} {\bibfnamefont {B.~A.}\ \bibnamefont {Bernevig}}\ and\ \bibinfo {author} {\bibfnamefont {N.}~\bibnamefont {Regnault}},\ }\bibfield  {title} {\bibinfo {title} {Emergent many-body translational symmetries of {A}belian and non-{A}belian fractionally filled topological insulators},\ }\href@noop {} {\bibfield  {journal} {\bibinfo  {journal} {Phys. Rev. B}\ }\textbf {\bibinfo {volume} {85}},\ \bibinfo {pages} {075128} (\bibinfo {year} {2012})}\BibitemShut {NoStop}%
\bibitem [{\citenamefont {Sterdyniak}\ \emph {et~al.}(2011)\citenamefont {Sterdyniak}, \citenamefont {Regnault},\ and\ \citenamefont {Bernevig}}]{SM-Sterdyniak2011}%
  \BibitemOpen
  \bibfield  {author} {\bibinfo {author} {\bibfnamefont {A.}~\bibnamefont {Sterdyniak}}, \bibinfo {author} {\bibfnamefont {N.}~\bibnamefont {Regnault}},\ and\ \bibinfo {author} {\bibfnamefont {B.~A.}\ \bibnamefont {Bernevig}},\ }\bibfield  {title} {\bibinfo {title} {Extracting excitations from model state entanglement},\ }\href@noop {} {\bibfield  {journal} {\bibinfo  {journal} {Phys. Rev. Lett.}\ }\textbf {\bibinfo {volume} {106}},\ \bibinfo {pages} {100405} (\bibinfo {year} {2011})}\BibitemShut {NoStop}%
\bibitem [{\citenamefont {Niu}\ \emph {et~al.}(1985)\citenamefont {Niu}, \citenamefont {Thouless},\ and\ \citenamefont {Wu}}]{SM-NiuThoulessWu1985}%
  \BibitemOpen
  \bibfield  {author} {\bibinfo {author} {\bibfnamefont {Q.}~\bibnamefont {Niu}}, \bibinfo {author} {\bibfnamefont {D.~J.}\ \bibnamefont {Thouless}},\ and\ \bibinfo {author} {\bibfnamefont {Y.-S.}\ \bibnamefont {Wu}},\ }\bibfield  {title} {\bibinfo {title} {Quantized {H}all conductance as a topological invariant},\ }\href@noop {} {\bibfield  {journal} {\bibinfo  {journal} {Phys. Rev. B}\ }\textbf {\bibinfo {volume} {31}},\ \bibinfo {pages} {3372} (\bibinfo {year} {1985})}\BibitemShut {NoStop}%
\bibitem [{\citenamefont {Liu}\ \emph {et~al.}(2013)\citenamefont {Liu}, \citenamefont {Repellin}, \citenamefont {Bernevig},\ and\ \citenamefont {Regnault}}]{SM-LiuRepellin2012}%
  \BibitemOpen
  \bibfield  {author} {\bibinfo {author} {\bibfnamefont {T.}~\bibnamefont {Liu}}, \bibinfo {author} {\bibfnamefont {C.}~\bibnamefont {Repellin}}, \bibinfo {author} {\bibfnamefont {B.~A.}\ \bibnamefont {Bernevig}},\ and\ \bibinfo {author} {\bibfnamefont {N.}~\bibnamefont {Regnault}},\ }\bibfield  {title} {\bibinfo {title} {Fractional {C}hern insulators beyond {L}aughlin states},\ }\href@noop {} {\bibfield  {journal} {\bibinfo  {journal} {Phys. Rev. B}\ }\textbf {\bibinfo {volume} {87}},\ \bibinfo {pages} {205136} (\bibinfo {year} {2013})}\BibitemShut {NoStop}%
\bibitem [{\citenamefont {Jackson}\ \emph {et~al.}(2015)\citenamefont {Jackson}, \citenamefont {M{\"o}ller},\ and\ \citenamefont {Roy}}]{SM-Jackson2015}%
  \BibitemOpen
  \bibfield  {author} {\bibinfo {author} {\bibfnamefont {T.~S.}\ \bibnamefont {Jackson}}, \bibinfo {author} {\bibfnamefont {G.}~\bibnamefont {M{\"o}ller}},\ and\ \bibinfo {author} {\bibfnamefont {R.}~\bibnamefont {Roy}},\ }\bibfield  {title} {\bibinfo {title} {Geometric stability of topological lattice phases},\ }\href@noop {} {\bibfield  {journal} {\bibinfo  {journal} {Nat. Commun.}\ }\textbf {\bibinfo {volume} {6}},\ \bibinfo {pages} {8629} (\bibinfo {year} {2015})}\BibitemShut {NoStop}%
\bibitem [{\citenamefont {Sharma}\ \emph {et~al.}(2024)\citenamefont {Sharma}, \citenamefont {Peng},\ and\ \citenamefont {Sheng}}]{SM-Sharma2024}%
  \BibitemOpen
  \bibfield  {author} {\bibinfo {author} {\bibfnamefont {P.}~\bibnamefont {Sharma}}, \bibinfo {author} {\bibfnamefont {Y.}~\bibnamefont {Peng}},\ and\ \bibinfo {author} {\bibfnamefont {D.~N.}\ \bibnamefont {Sheng}},\ }\bibfield  {title} {\bibinfo {title} {Topological quantum phase transitions driven by a displacement field in the twisted {MoTe}$_2$ bilayers},\ }\href@noop {} {\bibfield  {journal} {\bibinfo  {journal} {Phys. Rev. B}\ }\textbf {\bibinfo {volume} {110}},\ \bibinfo {pages} {125142} (\bibinfo {year} {2024})}\BibitemShut {NoStop}%
\bibitem [{\citenamefont {Ledwith}\ \emph {et~al.}(2020)\citenamefont {Ledwith}, \citenamefont {Tarnopolsky}, \citenamefont {Khalaf},\ and\ \citenamefont {Vishwanath}}]{SM-Ledwith2020}%
  \BibitemOpen
  \bibfield  {author} {\bibinfo {author} {\bibfnamefont {P.~J.}\ \bibnamefont {Ledwith}}, \bibinfo {author} {\bibfnamefont {G.}~\bibnamefont {Tarnopolsky}}, \bibinfo {author} {\bibfnamefont {E.}~\bibnamefont {Khalaf}},\ and\ \bibinfo {author} {\bibfnamefont {A.}~\bibnamefont {Vishwanath}},\ }\bibfield  {title} {\bibinfo {title} {Fractional {C}hern insulator states in twisted bilayer graphene: An analytical approach},\ }\href@noop {} {\bibfield  {journal} {\bibinfo  {journal} {Phys. Rev. Research}\ }\textbf {\bibinfo {volume} {2}},\ \bibinfo {pages} {023237} (\bibinfo {year} {2020})}\BibitemShut {NoStop}%
\bibitem [{\citenamefont {Parker}\ \emph {et~al.}(2026)\citenamefont {Parker}, \citenamefont {Ledwith}, \citenamefont {Khalaf}, \citenamefont {Soejima}, \citenamefont {Hauschild}, \citenamefont {Xie}, \citenamefont {Pierce}, \citenamefont {Zaletel}, \citenamefont {Yacoby},\ and\ \citenamefont {Vishwanath}}]{SM-Parker2026}%
  \BibitemOpen
  \bibfield  {author} {\bibinfo {author} {\bibfnamefont {D.}~\bibnamefont {Parker}}, \bibinfo {author} {\bibfnamefont {P.}~\bibnamefont {Ledwith}}, \bibinfo {author} {\bibfnamefont {E.}~\bibnamefont {Khalaf}}, \bibinfo {author} {\bibfnamefont {T.}~\bibnamefont {Soejima}}, \bibinfo {author} {\bibfnamefont {J.}~\bibnamefont {Hauschild}}, \bibinfo {author} {\bibfnamefont {Y.}~\bibnamefont {Xie}}, \bibinfo {author} {\bibfnamefont {A.}~\bibnamefont {Pierce}}, \bibinfo {author} {\bibfnamefont {M.~P.}\ \bibnamefont {Zaletel}}, \bibinfo {author} {\bibfnamefont {A.}~\bibnamefont {Yacoby}},\ and\ \bibinfo {author} {\bibfnamefont {A.}~\bibnamefont {Vishwanath}},\ }\bibfield  {title} {\bibinfo {title} {Field-tuned and zero-field fractional {C}hern insulators in twisted bilayer graphene},\ }\href@noop {} {\bibfield  {journal} {\bibinfo  {journal} {Phys. Rev. B}\ }\textbf {\bibinfo {volume} {114}},\ \bibinfo {pages} {295104} (\bibinfo {year} {2026})}\BibitemShut {NoStop}%
\end{thebibliography}

\clearpage
\onecolumngrid
\setcounter{equation}{0}\setcounter{figure}{0}\setcounter{table}{0}\setcounter{section}{0}
\renewcommand{\theequation}{S\arabic{equation}}
\renewcommand{\thefigure}{S\arabic{figure}}
\renewcommand{\thetable}{S\arabic{table}}
\renewcommand{\theHequation}{S\arabic{equation}}
\renewcommand{\theHfigure}{S\arabic{figure}}
\renewcommand{\theHtable}{S\arabic{table}}
\renewcommand{\theHsection}{S\arabic{section}}
\begin{center}
{\large\bfseries Supplemental Material: The blind spot of quantum geometry in fractional Chern insulators}\\[1em]
Zhengyue Chen$^{1,2}$ and Sheng Ran$^{1}$\\[0.5em]
{\small\itshape $^1$Department of Physics, Washington University in St. Louis, St. Louis, Missouri 63130, USA\\
$^2$Institute of Materials Science \& Engineering, Washington University in St. Louis, St. Louis, Missouri 63130, USA}
\end{center}
\vspace{1em}

The main text reports $N=12$ particles on the $6\times6$ torus. Sections S1 and S2 give the construction and the definitions of
the tests. Section S3 gives the details of the $N=12$ calculation and the low states that set its gap. Section S4 gives the same
analysis for $N=8$ on the $6\times4$ torus, on a finer grid of $21$ values of $\zeta$, and for $N=10$ on $6\times5$; on these two
tori the momentum of the lowest excitation of the $6\times6$ torus is absent and the FCI region extends to larger $s^2$. Section S5
compares the tori, Sec.~S6 other interactions, and Sec.~S7 gives the conventions for the defect. All tori are $L_x\times L_y$ unit
cells of the checkerboard lattice with periodic boundary conditions along the two lattice vectors; the family of bands varies along
$k_x$ only. The data shown in the figures and the code that produced them are openly available~\cite{SM-DataDeposit}.

\section{S1. The construction}

\paragraph{Base band.} The two-orbital checkerboard model of Ref.~\cite{SM-Sun2011} is $h_{\bm k}=\bm d(\bm k)\cdot\bm\sigma$ with
\begin{equation}
 \bm d(\bm k)=\big(2t_1\cos\tfrac{k_x}{2}\cos\tfrac{k_y}{2},\ 2t_1\sin\tfrac{k_x}{2}\sin\tfrac{k_y}{2},\ m+2t_2(\cos k_x-\cos k_y)\big),
\end{equation}
at $t_1=1$, $t_2=1/(2+\sqrt2)$ and $m=0$, the parameters at which the lower band carries Chern number $-1$; its width is $2(\sqrt2-1)=0.83$ and it is separated from the upper band by $2.34$. Its
cell-periodic lower eigenvector is $|v_{\bm k}\rangle\in\mathbb C^2$; the two components live on the two sublattices, so the lifted
band carries seven orbitals on each sublattice site. The mean trace defect of the base band is $\langle\tr g-|\Omega|\rangle=0.00097$
($T=0.006$ in the convention of Eq.~(2) of the main text). In the many-body calculations the band is treated as flat: only the
interaction projected onto it enters.

\paragraph{Loops.} With $\phi(k)=(1,\cos k,\sin k,\cos2k,\sin2k,\cos3k,\sin3k)^{\mathsf T}$ and $u(k)=C\phi(k)$,
the norm and speed are quadratic forms in $\phi$ with the Gram matrix $G=C^{\mathsf T}C$:
$|u|^2=\phi^{\mathsf T}G\phi$ and $|\partial_ku|^2=\phi'^{\mathsf T}G\phi'$. For the diagonal $G$ of Eq.~(6) of
the main text both forms are constant in $k$, $|u|^2=1$ and $|\partial_ku|^2=s^2(w_1+4w_2+9w_3)$, because
$\cos^2mk+\sin^2mk=1$. The unit-speed line $w_1+4w_2+9w_3=1$ is therefore the set of loops of speed $s$. A real
loop has $\langle u|\partial_ku\rangle=\frac12\partial_k|u|^2=0$, so it carries no Berry connection.

\paragraph{Number of harmonics.} Finite-range hopping requires the components of $u$ to be trigonometric
polynomials, and the degree bounds the hopping range: with degree three the lifted model has hopping range
$(7,1)$ in the two directions, the projected density spans seven cells and the projected interaction eight. The
constraints $|u|^2=1$, $|\partial u|^2=s^2$ are linear in $G$. At degree one the matched set is a single
point, the circle of latitude $u=(\sqrt{1-s^2},\,s\cos k,\,s\sin k)$.
At degree two it is one line segment whose ends are rank-deficient. At degree three it is six-dimensional; the
diagonal family used here is a two-parameter slice of that set.

\paragraph{Lift and Hamiltonian.} $J(k_x)$ is the $14\times2$ matrix with columns $u_p(k_x)\oplus0$ and
$0\oplus u_q(k_x)$, where $u_p$, $u_q$ are the loops with Gram matrices $G(p)$, $G(q)$ on the segment
$G(t)=(1-t)G_A+tG_B$, $p=\zeta/2$, $q=\frac14+\frac34\zeta$. Two properties of $J$ are used below: $J^{\dagger}J=1$ (each column
is a unit vector and the two columns occupy disjoint orbital blocks), and $J^{\dagger}\partial_xJ=0$ (each column is a real vector
of constant norm, so $\langle u|\partial_xu\rangle=\tfrac12\partial_x|u|^2=0$, and the blocks are disjoint). The Hamiltonian $H_{\bm k}=Jh_{\bm k}J^{\dagger}+4(1-JJ^{\dagger})$
has the lifted band at the energy of the checkerboard lower band, one band at that of the upper checkerboard band and twelve at $+4$,
the same spectrum for every $(\zeta,s^2)$. The seven orbitals of the first block sit on one checkerboard sublattice and the seven of the
second block on the other, at positions that do not depend on $(\zeta,s^2)$, so the density operator of each sublattice, and with it the
nearest-neighbor interaction, is the same operator for the whole family.

\paragraph{Derivation of Eq.~(5) of the main text.} Write $P_v=|v\rangle\langle v|$ for the base-band projector and
$P=JP_vJ^{\dagger}$ for the lifted one, with $J=J(k_x)$. With $\partial_yJ=0$,
\begin{equation}
 \partial_jP=J(\partial_jP_v)J^{\dagger}+\delta_{jx}\big[(\partial_xJ)P_vJ^{\dagger}+JP_v(\partial_xJ)^{\dagger}\big].
\end{equation}
Insert this into $Q_{ij}=\tr(P\,\partial_iP\,\partial_jP)$ and use $J^{\dagger}J=1$, $J^{\dagger}\partial_xJ=0$ and
$P_v(\partial_jP_v)P_v=0$: every cross term between the two brackets vanishes, the first bracket reproduces $\tr(P_v\partial_iP_v\partial_jP_v)$,
and the only surviving new term is $\delta_{ix}\delta_{jx}\tr\!\big(P_v\,(\partial_xJ)^{\dagger}(\partial_xJ)\,P_v\big)
=\delta_{ix}\delta_{jx}\,|\partial_xu|^2=\delta_{ix}\delta_{jx}\,s^2$, because $(\partial_xJ)^{\dagger}(\partial_xJ)=|\partial_xu|^2\,\mathbb 1$
for two loops of the same speed. Hence $Q[\psi]=Q[v]+s^2\,dk_x\otimes dk_x$ for every pair of loops of speed $s$, whatever their
shape. The three quantities used, $|u|^2$, $|\partial_xu|^2$ and $\langle u|\partial_xu\rangle$, are the quadratic forms
$\phi^{\mathsf T}G\phi$, $\phi'^{\mathsf T}G\phi'$ and $\phi^{\mathsf T}G\phi'$; they are linear in $G$, so if they take the same
values at $G_A$ and $G_B$ they take them on the whole segment $G(t)=(1-t)G_A+tG_B$, which is why the identity holds for every $\zeta$.

\paragraph{Numerical checks.} At all $315$ points of the $(\zeta,s^2)$ map the QGT of the lifted band is compared pointwise with that
of band $A$ at the same $s^2$ on a $24\times24$ mesh: the maximum difference of any component is below
$10^{-10}$, the isometry defect $\|J^{\dagger}J-1\|$ below $10^{-15}$, and the Chern number of the lifted band
is $-1$ to $10^{-8}$. The conversion $T=2\pi(s^2+0.001)$ was checked by direct integration of $\tr g-|\Omega|$ on
a $48\times48$ mesh ($s^2=0.6$: $T=3.776$; $s^2=0.8$: $T=5.033$).

\section{S2. Diagnostics and thresholds}

\paragraph{Projected interaction.} The microscopic interaction is a nearest-neighbor density repulsion $V_1$ between the two
sublattices of the checkerboard lattice. With the seven orbitals of each sublattice at the same position, its projection onto the
lifted band reads
\begin{equation}
 H=\frac{V_1}{N_c}\sum_{\bm k,\bm p,\bm q}v(\bm q)\,f^{(1)}_{\bm k+\bm q,\bm k}\,f^{(2)}_{\bm p-\bm q,\bm p}\,
 c^{\dagger}_{\bm k+\bm q}c^{\dagger}_{\bm p-\bm q}c_{\bm p}c_{\bm k},\qquad
 v(\bm q)=(1+e^{-iq_x})(1+e^{-iq_y}),
 \label{eq:sm-H}
\end{equation}
where $f^{(1)}_{\bm k',\bm k}=\langle\psi^{(1)}_{\bm k'}|\psi^{(1)}_{\bm k}\rangle$ and $f^{(2)}$ are the block form factors of the
upper and lower seven components of $|\psi_{\bm k}\rangle$ and $v(\bm q)$ sums the four bonds of one site. Here $|\psi_{\bm k}\rangle$ is in the periodic cell gauge: the eigenvector of $h_{\bm k}$,
which obeys $h_{\bm k+2\pi\hat e_i}=\sigma_zh_{\bm k}\sigma_z$, is multiplied by $\operatorname{diag}(1,e^{i(k_x+k_y)/2})$ on the two
sublattice blocks, which makes it periodic in $\bm k$ and places the second sublattice at $(\tfrac12,\tfrac12)$ in the cell. Assembling the
interaction from the unmodified eigenvectors instead, with the kernel $4\cos\tfrac{q_x}{2}\cos\tfrac{q_y}{2}$ and the phase
$e^{i(G_x+G_y)/2}$ on the second block when a momentum is folded back by a reciprocal vector $\bm G$, gives the same spectrum (all $495$
levels of $N=4$ on $3\times4$ and all $18\,564$ of $N=6$ on $6\times3$, to $10^{-13}$), and so does a real-space assembly of the four
bonds ($N=4$ on $3\times4$). Only this normal-ordered two-body term is kept; the one-body term that
normal ordering generates, an interaction-induced dispersion, is not included. The torus has
$N_c=L_xL_y$ unit cells and $N=N_c/3$ fermions; total momentum is conserved and each of the $N_c$ sectors is diagonalized
separately (dimension at most $30\,709$ on $6\times4$, $1.0\times10^6$ on $6\times5$, $3.5\times10^7$ on $6\times6$). The form factors are the only place where
$\zeta$ and $s^2$ enter.

\paragraph{The lift as a smearing of the interaction.} For the diagonal Gram matrices of Eq.~(6) of the main text the overlap of
a loop with itself depends only on the separation,
\begin{equation}
 \langle u(k_x)|u(k_x+q)\rangle=c(q)=g_0+s^2\sum_{m=1}^{3}w_m\cos mq=\sum_{d=-3}^{3}P(d)\,e^{iqd},\qquad
 P(0)=g_0,\quad P(\pm m)=\tfrac12s^2w_m .
\end{equation}
The block form factors of the lifted band are therefore those of the base band multiplied by a function of the momentum transfer
alone: with $|v_{\bm k}\rangle=(v_{a,\bm k},v_{b,\bm k})$,
$f^{(1)}_{\bm k+\bm q,\bm k}=c_p(q_x)\,v^{*}_{a,\bm k+\bm q}v_{a,\bm k}$ and
$f^{(2)}_{\bm p-\bm q,\bm p}=c_q(q_x)\,v^{*}_{b,\bm p-\bm q}v_{b,\bm p}$, where $c_p$ and $c_q$ are the overlaps of the loops
$u_p$ and $u_q$. Equation~\eqref{eq:sm-H} for the lifted band is then exactly the Hamiltonian of the two-orbital base band with
\begin{equation}
 v(\bm q)\ \longrightarrow\ v(\bm q)\,c_p(q_x)\,c_q(q_x).
\end{equation}
Since $P(d)\ge0$ and $\sum_dP(d)=1$, multiplying a sublattice density by $c(q_x)$ convolves it along $x$ with the distribution
$P$. Its variance is $\sum_dP(d)\,d^2=s^2\sum_mm^2w_m=s^2$ on the line $w_1+4w_2+9w_3=1$: the metric that the lift adds in
Eq.~(5) of the main text is the variance of the smearing, for every member of the family. Bands that differ in $\zeta$ have the
same variance and different higher moments: $\langle d^4\rangle/s^2=3.64$ and $3.94$ for the two blocks of band $A$, $4.24$ and
$4.84$ for those of band $B$. At $s^2=0.8$ the factor $c_pc_q$ at $q_x=\pi/3$, $2\pi/3$, $\pi$ is $0.47$, $0.18$, $0.14$ for
band $A$ and $0.50$, $0.41$, $0.58$ for band $B$; at $s^2=0.1$ it is $0.92$, $0.86$, $0.85$ and $0.93$, $0.91$, $0.94$. The
identity holds to $3\times10^{-16}$ in the form factors on the $6\times4$, $6\times5$ and $4\times6$ tori.

\paragraph{Criterion and regions.} A point $(\zeta,s^2)$ is called an FCI when four conditions hold. (i) At zero twist the
three lowest states of the full spectrum lie one in each of the momentum sectors of the $(1,3)$-admissible root configurations
folded onto the torus~\cite{SM-BernevigRegnault2012}, which are $(0,0),(2,0),(4,0)$ on $6\times4$, $(1,0),(3,0),(5,0)$ on
$6\times5$, $(0,0),(0,2),(0,4)$ on $4\times6$, and all three in $(0,0)$ on $6\times6$. We call these three states the Laughlin triplet, their spread $E_3-E_1$ the
splitting and $\Delta=E_4-E_3$ the gap, with $E_4$ the lowest level outside the triplet. (ii) The spectral flow passes. (iii) The $N_A=3$ entanglement count is resolved.
(iv) The many-body Chern number of the triplet is $-1$. The last three are defined in the paragraphs below. In Fig.~3 of the
main text and in Fig.~\ref{fig:sm-maps} the FCI region of a column is every $s^2$ below the first one at which (i) or (ii)
fails; a cell above it is marginal when (i) still holds and not FCI when it does not.

\paragraph{Spectral flow.} Twisted boundary conditions shift the allowed momenta to $k_i=(2\pi n_i+\theta_i)/L_i$. Each flux
line is sampled at $17$ values $\theta=2\pi m/16$, $m=0,\dots,16$, and the lowest six levels of every sector are recomputed at
each. The flow passes when the lowest three never cross the fourth (the number of adjacent intervals in which the third and
fourth level exchange is zero) and $\min_\theta(E_4-E_3)>\max_\theta(E_3-E_1)$. At $N=12$ both flux lines are scanned in the sectors $(0,0)$, $(0,2)$ and $(0,4)$, which hold the triplet and the lowest excitation, with four levels each; all $36$ sectors are computed at zero twist and at one generic twist, $(\theta_x,\theta_y)=(0.7,1.9)$.

\paragraph{Particle entanglement spectrum.} From the equal-weight mixture $\rho=\tfrac13\sum_i|\psi_i\rangle\langle\psi_i|$ of
the three manifold states, $N-N_A$ particles are traced out; the reduced density matrix $\rho_A$ is block diagonal in the
total momentum of the $N_A$ kept particles, and $\xi=-\ln\lambda$ for its eigenvalues $\lambda$. For a Laughlin state the number
of levels below the entanglement gap equals the number of $(1,3)$-admissible configurations of $N_A$ particles on $N_c$ orbitals,
$228$, $1088$ and $2730$ for $N_A=2,3,4$ on $24$ orbitals~\cite{SM-Sterdyniak2011}. The count is called resolved when the gap
$\delta\xi=\xi_{n+1}-\xi_n$ above the $n$-th level is at least three times the largest spacing among the next $n/2$ levels above it. On $36$ orbitals the $N_A=3$ count is $4872$ and only $2268$ levels lie above it, fewer than $n/2$; there the window is the lowest $83\%$ of the levels above the gap, the fraction that $n/2$ amounts to at $N=10$. The criterion requires the $N_A=3$ count. When the manifold contains an exactly
degenerate pair inside one momentum sector, the equal-weight mixture contains the full projector onto the pair, so the
PES does not depend on the basis chosen within it.

\paragraph{Many-body Chern number.} On a $6\times6$ mesh of twist angles $(\theta_x,\theta_y)\in[0,2\pi)^2$ the three manifold
states are followed in their momentum sectors and the $3\times3$ overlap matrices between neighboring mesh points define link
variables $U_\mu(\bm\theta)=\det\langle\Psi(\bm\theta)|\Psi(\bm\theta+\hat\mu)\rangle/|\det\cdots|$. The Chern number is
$C=\frac1{2\pi}\sum_{\text{plaquettes}}\arg\big(U_xU_y U_x^{-1}U_y^{-1}\big)$~\cite{SM-NiuThoulessWu1985}; it is called quantized
when $|C+1|<10^{-8}$ and undefined when a link is singular, that is, when the three states leave their momentum sectors somewhere
on the mesh, or, at $N=12$, when the three tracked states are not the three lowest levels of the full spectrum at a twist where all sectors were computed. Translation symmetry survives the twists, so every mesh point costs three sector diagonalizations.
An undefined value is a physical statement, not a numerical failure: the Chern number of a three-state bundle is an integer only
if the bundle is separated from all other states everywhere on the twist torus, and where another level reaches it no isolated
triplet exists to carry one. The crossings in the spectral flow of Fig.~2(c) of the main text are the same event along a single
line of the twist torus.

\paragraph{Structure factor.} The projected static structure factor of the triplet is $S(\bm q)=\tfrac13\sum_{i=1}^3\langle\psi_i|\rho_{\bm q}\rho_{-\bm q}|\psi_i\rangle$ with $\rho_{\bm q}$ the projected density.

\section{S3. $N=12$ on the $6\times6$ torus}

\begin{figure}[h]
\centering
\includegraphics[width=\textwidth]{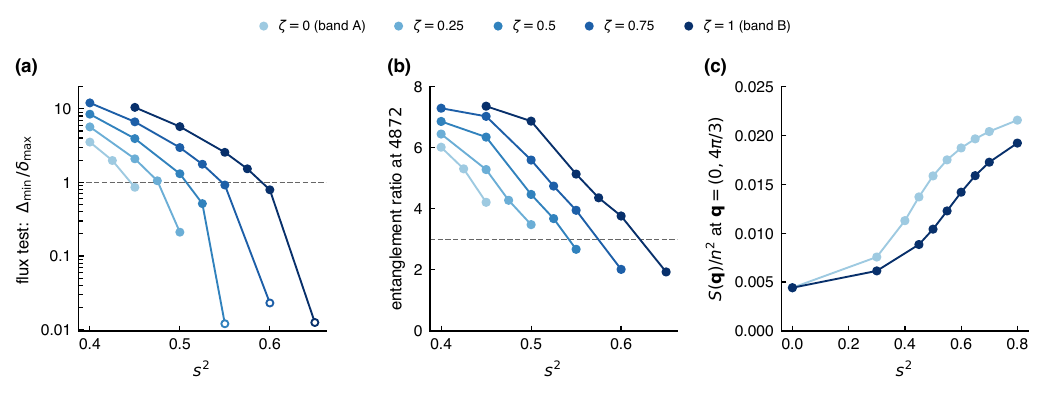}
\caption{The tests behind Fig.~3 of the main text along its five columns ($N=12$, $6\times6$). (a) Flux test: the smallest gap over
both flux lines divided by the largest splitting of the triplet; the test asks for more than one (dashed line) and no crossing.
Open symbols: a level crosses the triplet under flux; these ratios, $0.00$ to $0.02$, are drawn no lower than $0.012$.
(b) Entanglement test: the gap at the count $4872$ divided by the largest spacing in the window above it; the test asks for at
least three (dashed line). (c) Structure factor $S(\bm q)/n^2$ at $\bm q=(0,4\pi/3)$ for the three lowest levels of sector
$(0,0)$, bands $A$ and $B$.}
\label{fig:sm-n12tests}
\end{figure}

\paragraph{Calculation.} Each momentum sector has $3.48\times10^7$ states. The Hamiltonian is applied without storing its matrix
and the lowest levels are converged to a residual of $10^{-10}V_1$. At the $24$ cells of Fig.~3 of the main
text where the three lowest levels are the Laughlin triplet the zero-twist spectrum is computed in all $36$ sectors (four levels in $(0,0)$, $(0,2)$, $(0,4)$, two elsewhere), the flux scans and the Chern number as
described in Sec.~S2, and the entanglement spectrum from the three lowest levels of sector $(0,0)$;
Fig.~\ref{fig:sm-n12tests}(a,b) shows the flux and the entanglement test at these cells. A cell is called not FCI when a
level of another sector lies below the third level of $(0,0)$; for the cells far above the boundary this was established from the
sectors $(0,0)$, $(0,2)$, $(0,4)$ alone.

\paragraph{Boundary.} The highest cell that passes all four tests and the first that fails are $0.425/0.45$, $0.475/0.50$,
$0.50/0.525$, $0.525/0.55$ and $0.575/0.60$ for $\zeta=0,\tfrac14,\tfrac12,\tfrac34,1$, against $0.70$--$0.85$ at $N=10$ on $6\times5$
and $0.70$--$0.90$ at $N=8$ on $6\times4$ (Sec.~S4). In every column the first test to fail is the flux test, and in
the five cells where it fails without a crossing the entanglement count and $C=-1$ still hold; $C$ is undefined at the three
cells where a level crosses. The many-body Chern number is the
most tolerant of the four tests and the flux test the least.

\paragraph{The slice of Fig.~2.} At $s^2=0.55$ band $B$ has $\Delta=0.0103V_1$, splitting $0.0017V_1$, a smallest gap of
$0.0103V_1$ along $\theta_x$ and an entanglement gap $\delta\xi=0.92$ at the count $4872$. For band $A$ the lowest level of the
sectors $(0,\pm2)$ lies $0.0038V_1$ below the third level of $(0,0)$; the flow and the entanglement spectrum of Fig.~2(c,e) are
those of the three lowest levels of sector $(0,0)$, which cross other levels three times along $\theta_x$ and have
$\delta\xi=0.03$ at the count.

\paragraph{Low states at momentum $(0,\pm2\pi/3)$.} On this torus the gap of every cell is set by the sectors $(0,\pm2)$, that is,
by an excitation of momentum $(0,\pm2\pi/3)$ relative to the triplet. At $s^2=0$ the lowest excitation already lies there and at
$(\pm2,0)$, $0.105V_1$ above the ground state (the two axes are equivalent at $s^2=0$); with $s^2$ it comes down along $y$ only. At
$(\zeta,s^2)=(\tfrac12,0.50)$ the levels are $0$, $0.0009$, $0.0024$ in $(0,0)$ and $0.0090$, $0.0100$, $0.0137$ in each of
$(0,\pm2)$, with every other level above $0.055$. The three low states of $(0,2)$ do not carry the Laughlin count: their
entanglement ratio at $4872$ is $0.21$, $0.03$ and $0.13$ at $s^2=0.50$ for $\zeta=\tfrac12$, $1$ and $0$, against $4.47$,
$6.87$ and $1.39$ for the three states of $(0,0)$. Deep on the large-$s^2$ side (band $A$, $s^2=0.80$) the nine states form
three groups of three, each degenerate across $(0,0)$, $(0,2)$, $(0,4)$ to better than $10^{-4}V_1$, which is what a broken
translation of period three along $y$ gives on a finite torus.

\paragraph{Structure factor.} Figure~\ref{fig:sm-n12tests}(c) shows the structure factor of the three lowest levels of sector $(0,0)$ at
$\bm q=(0,4\pi/3)$, with $n=36$ the number of unit cells. At $s^2=0$ there is no peak ($S/n^2\le0.005$ at every $\bm q\ne0$).
With $s^2$ one peak grows, at $\bm q=(0,4\pi/3)$; along $x$ and away from the axes nothing grows. The growth is smooth and has no
jump at the boundary of Fig.~3. A charge order of period three would give $1/9$. Between tori with $L_y=6$ the peak at
$s^2=0.80$ is $0.023$, $0.025$, $0.022$ for $n=24$, $30$, $36$ (band $A$) and $0.022$, $0.021$, $0.019$ (band $B$), while at
$s^2=0$ its maximum falls as $1/n$; only $L_x$ changes between these tori.

\section{S4. $N=8$ on the $6\times4$ torus and $N=10$ on the $6\times5$ torus}

\begin{figure}[h]
\centering
\includegraphics[width=0.85\textwidth]{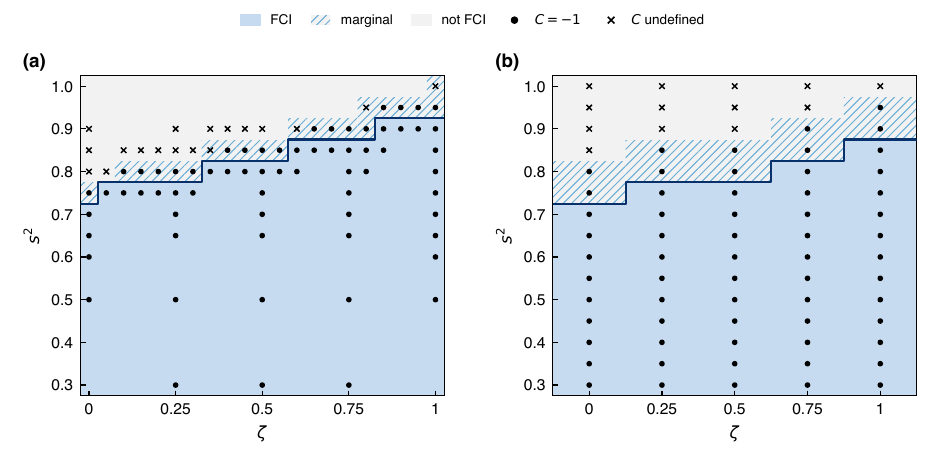}
\caption{Phase diagrams on the blind plane at (a) $N=8$ on the $6\times4$ torus and (b) $N=10$ on the $6\times5$ torus
(nearest-neighbor $V_1$), in the encoding of Fig.~3 of the main text and on a common $s^2$ scale. Blue: FCI, every $s^2$ up to the
highest one at which the flux-insertion test is passed (solid line). Hatched: the three lowest states at zero twist are still the
Laughlin triplet but the flux test fails; in (a) a level from another momentum sector crosses them ($8$ cells) or their gap to
the fourth level is smaller than their own splitting ($14$ cells). Grey: the three lowest states are not the Laughlin triplet.
Points: every cell at which the many-body Chern number of the three-state bundle was computed, filled $C=-1$, cross undefined
($85$ cells in (a), all $75$ cells of (b)). In (b) every cell was computed with all four tests.}
\label{fig:sm-maps}
\end{figure}

\paragraph{Phase diagram at $N=8$.} Figure~\ref{fig:sm-maps}(a) shows the whole plane. At small $s^2$
every $\zeta$ is an FCI: there the QGT-blind data are too weak to matter. The FCI region
ends at $s^2=0.70$ for $\zeta=0$ and at $s^2=0.90$ for $\zeta=1$, and its boundary rises monotonically with
$\zeta$: the blind coordinate moves it by $0.2$ in $s^2$, or $1.3$ in $T$. The boundary is set by the
flux-insertion test. Above it lies a strip at most two grid cells wide in which the three lowest states are still
the Laughlin triplet, the $N_A=3$ entanglement count still holds, and the Chern number of the three states is $-1$
wherever it is defined, but the triplet is not isolated under flux. In $8$ of its $22$ cells a level from another
sector crosses it; in the other $14$ nothing crosses and the gap is merely smaller than the splitting, by a ratio
that falls continuously through one. We assign this strip to neither side. It measures how well the boundary is
known: one grid cell, $0.05$ in $s^2$, a quarter of its displacement along $\zeta$. Comparing the gap with the
splitting at zero twist only~\cite{SM-LiuRepellin2012,SM-Jackson2015} moves the boundary up by one cell in five of the
$21$ columns and leaves the others unchanged.

\paragraph{Phase diagram at $N=10$.} Figure~\ref{fig:sm-maps}(b) shows the phase diagram on the five columns
$\zeta=0,\tfrac14,\tfrac12,\tfrac34,1$ for $N=10$ on the $6\times5$ torus. All four tests were run at each of the $75$ cells with
$0.30\le s^2\le1.00$: the zero-twist spectrum in all $30$ momentum sectors, the spectral flow along $\theta_x$ and along $\theta_y$ ($17$
twists each, all sectors), the entanglement spectrum, and the Chern number. The FCI
region ends at $s^2=0.70$, $0.75$, $0.75$, $0.80$, $0.85$ on the five columns, against $0.70$, $0.75$, $0.80$, $0.85$, $0.90$ at
$N=8$: the boundary is unchanged in two columns and one grid cell lower in three, and at both sizes it rises monotonically
with $\zeta$, by $0.15$ at $N=10$ and by $0.20$ at $N=8$. Of the $75$ cells, $52$ are FCI, $10$ are marginal (the two cells above the
boundary in every column), and at $13$ the three lowest states at zero twist are not the Laughlin triplet. The first failure is
never a crossing: at all $62$ cells with the triplet the three states remain the lowest three along both flux lines, and the ratio
of the smallest gap to the largest splitting falls from $1.02$--$1.47$ at the highest passing cell of each column to $0.41$--$0.74$
one cell higher. Where the triplet exists at both sizes ($39$ cells with $0.50\le s^2\le0.90$), the $N=10$ gap is $0.5$--$0.9$ of
the $N=8$ gap at the same $(\zeta,s^2)$ ($0.35$ at $(\tfrac34,0.90)$) and the splitting is $1.7$--$4.2$ times larger, which lowers the boundary and widens the
marginal strip (two cells in every column, against $22$ cells in $21$ columns at $N=8$). Two tori of different aspect ratio do not
separate the effect of $N$ from that of the shape.

\paragraph{The other tests at $N=8$ and $N=10$.} At $N=8$ the flow and the PES were computed at $115$ cells: all $92$ that pass
the flux test resolve the $N_A=3$ count (the $N_A=2$ count at $90$ of them; the two exceptions are each the highest passing cell
of their column), and $C=-1$ at all $51$ FCI cells where the Chern number was computed, the $49$ of Fig.~\ref{fig:sm-maps}(a) and
the two end points at $s^2=0$. At $N=10$ the $N_A=2$ and $N_A=3$ counts ($375$ and $2\,530$ levels on $30$ orbitals) are resolved
at all $62$ cells with the triplet. At these $62$ cells the three tracked states are also the three lowest states of the full
spectrum at the two twists where all $30$ sectors were computed, $\bm\theta=(0,0)$ and $(0.7,1.9)$, and $C=-1$ with
$|\det\langle\Psi(\bm\theta)|\Psi(\bm\theta+\hat\mu)\rangle|\ge0.23$ on every link; at the other $13$ cells the tracked states still
give $-1$, but they are not the three lowest states, and these cells are marked undefined. Both the count and the Chern number
therefore survive past the boundary: at $N=8$, $C=-1$ in $18$ of the $22$ marginal cells and is undefined in the four in which a
level of another sector crosses the triplet under flux. What is lost first at the boundary is the protection of the triplet by
the gap, not its topology. Fourteen of the eighteen undefined points of Fig.~\ref{fig:sm-maps}(a) have only two momentum sectors
among the three lowest states at zero twist [at $(\zeta,s^2)=(0,0.8)$ one state at $(0,0)$ and an exactly degenerate pair at
$(3,0)$]. Larger cuts fail first: the half cut at $N=8$ ($N_A=4$) is resolved at $s^2=0$ and for band $B$ at $0.3$ but at no
$\zeta$ for $s^2\ge0.6$, and at $N=10$ the $N_A=4$ count is lost at two of the five first failing cells and the half cut
($N_A=5$) at all eleven cells next to the boundary where it was computed. The structure factor of the triplet at $N=8$ has
$\max_{\bm q\ne0}S(\bm q)/n^2\le0.013$ at every cell where the triplet exists. The comparison of Fig.~2 of the main text gives the
same verdicts on these tori: at $s^2=0.8$ on $6\times4$ band $B$ passes all four tests with a gap six times its splitting and band
$A$ fails each, and on $6\times5$ the two cells of band $B$ at $s^2=0.80$ and $0.85$ are FCI while those of band $A$ are marginal
and not FCI.

\section{S5. Size and shape}

\paragraph{Five tori.} Table~\ref{tab:tori} compares the zero-twist gap at equal $(\zeta,s^2)$. The three tori whose length along
$y$ is a multiple of three contain the momentum $(0,\pm2\pi/3)$ and have smaller gaps at $s^2\ge0.5$ than the two that do not, at equal $N$ by a factor of $5.4$ to $9.0$ on $4\times6$ and of $1.2$ to $14$ on $5\times6$; on $6\times4$ and $6\times5$ the lowest excitation sits at the allowed momentum closest to it ($q_y=\pm\pi/2$ and
$\pm4\pi/5$) and stays high. The zero-twist gap closes near $s^2=0.5$ for band $A$ and near $0.65$--$0.70$ for band $B$ on both
$5\times6$ and $6\times6$, and near $0.8$ and above $0.9$ on $6\times4$ and $6\times5$. On $4\times6$ the low states fall in the
sectors of the triplet itself; there the three lowest states are the Laughlin triplet at all $45$ computed cells ($0.5\le s^2\le0.9$),
the flux test was not run, and at zero twist the gap exceeds the splitting up to $s^2=0.70$ at $\zeta=0$ and $0.85$ at $\zeta=1$,
the same order along $\zeta$ and the same displacement as on $6\times5$. On all five tori band $B$ has the larger gap from
$s^2\approx0.3$ on, up to where the gap of band $A$ closes, and wherever a gap closes that of band $A$ closes first. Not
established: the nature of the state at large $s^2$ (no real-space quantity was computed, and its peak is a fifth of that of a
charge order), whether the change is a sharp transition, and the thermodynamic limit (one $N=12$ torus, none with $L_y=9$).

\begin{table}[h]
\centering
\caption{Zero-twist gap $\Delta/V_1$ above the Laughlin triplet at equal $(\zeta,s^2)$ on five tori (band, $s^2$). A negative value
means that a level of another sector lies below the third level of the triplet.}
\label{tab:tori}
\small
\begin{tabular}{lccccc}
\toprule
torus & $A$, 0.30 & $A$, 0.50 & $B$, 0.30 & $B$, 0.50 & $B$, 0.60 \\
\midrule
$6\times4$, $N=8$ & 0.069 & 0.035 & 0.086 & 0.055 & 0.041 \\
$6\times5$, $N=10$ & 0.056 & 0.029 & 0.065 & 0.041 & 0.031 \\
$4\times6$, $N=8$ & & 0.0038 & & 0.0102 & 0.0048 \\
$5\times6$, $N=10$ & 0.050 & 0.0020 & 0.064 & 0.033 & 0.015 \\
$6\times6$, $N=12$ & 0.035 & $-0.0005$ & 0.054 & 0.017 & 0.0050 \\
\bottomrule
\end{tabular}
\end{table}

\begin{figure}[h]
\centering
\includegraphics[width=0.9\textwidth]{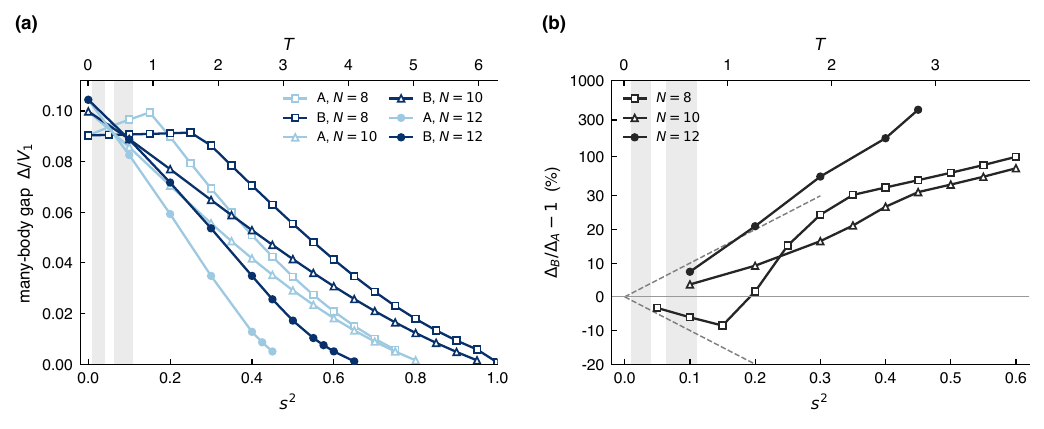}
\caption{Gap versus defect at the three sizes. (a) The many-body gap of band $A$ (light) and band $B$ (dark) versus $s^2$ for
$N=8$ on $6\times4$ (squares), $N=10$ on $6\times5$ (triangles) and $N=12$ on $6\times6$ (filled circles, the end rows of Fig.~4 of
the main text), wherever the three lowest levels are the Laughlin triplet; the top axis is the trace-condition violation
$T=2\pi(s^2+0.001)$, and the grey bands mark where twisted MoTe$_2$ (left) and magic-angle graphene (right) sit on it. (b) The
gap of band $B$ relative to band $A$ at the three sizes, up to $s^2=0.6$, on an axis that is linear between $\pm30\%$ and
logarithmic above; dashed lines, $\pm100\,s^2$ for $s^2\le0.3$, the size of the defect.}
\label{fig:sm-gap}
\end{figure}

\paragraph{Gap versus defect at three sizes.} Figure~\ref{fig:sm-gap} compares the two end rows, bands $A$ and $B$, on the three
tori of the phase diagrams. At $s^2=0$ the lift is trivial and the two bands coincide. For $s^2\le0.3$ the relative difference
$\Delta_B/\Delta_A-1$ is of the order of the defect itself: $-6.1\%$, $+1.6\%$, $+24\%$ at $s^2=0.1$, $0.2$, $0.3$ for $N=8$,
$+3.7\%$, $+9.2\%$, $+17\%$ for $N=10$ and $+7.5\%$, $+21\%$, $+54\%$ for $N=12$ (the other shapes give $+4.3\%$, $+12\%$, $+28\%$ on
$5\times6$ and $+8.0\%$, $+22\%$, $+48\%$ on $4\times6$), so its sign at $s^2\le0.2$ depends on the torus while its scale does not.
From $s^2\approx0.3$ on, band $B$ is the more stable FCI at every size, and the difference grows fastest on the $6\times6$ torus,
where the gap is set by the excitation at $(0,\pm2\pi/3)$ (Sec.~S3): at $s^2=0.40$ band $B$ has $1.4$ times the gap of band $A$ at
$N=8$, $1.3$ times at $N=10$ and $2.7$ times at $N=12$. Band $A$ loses the triplet between $s^2=0.45$ and $0.50$ at $N=12$, between $0.75$ and $0.80$ at
$N=8$ and between $0.80$ and $0.85$ at $N=10$. In terms of $T$: bands with identical $T$, identical Berry-curvature distribution
and identical everything else that the QGT reports differ in their FCI gap by an amount of order $T/2\pi$ for $T\lesssim2$, which is
a few percent in the range of present materials, by a factor of two at $T\approx4$ on $6\times4$ and at $T\approx2.2$ on $6\times6$,
and by the phase itself beyond.

\section{S6. Other interactions}

\begin{figure}[h]
\centering
\includegraphics[width=0.95\textwidth]{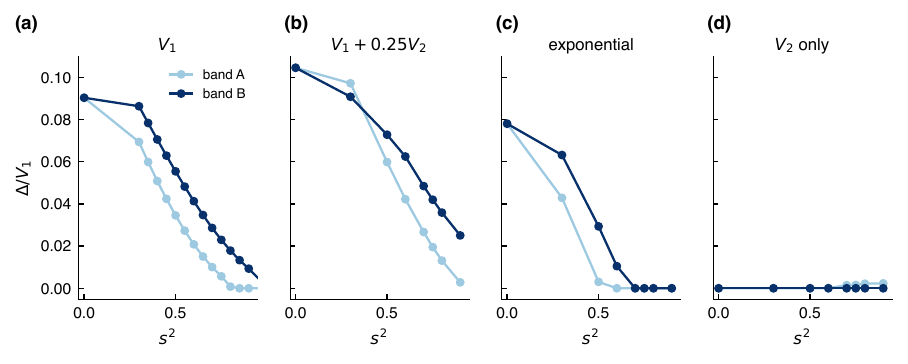}
\caption{Many-body gap of bands $A$ and $B$ versus $s^2$ for (a) the nearest-neighbor repulsion $V_1$ of the main text,
(b) $V_1$ with a second-neighbor term $V_2=0.25V_1$, (c) the exponential repulsion, (d) a pure second-neighbor repulsion.
Wherever a Laughlin triplet remains at $s^2\ge0.5$, band $A$ has the smaller gap; in (b) the two curves cross between $s^2=0.3$ and $0.5$. With $V_2$ alone there is no triplet at any $s^2$.}
\label{fig:sm-interactions}
\end{figure}

Three other repulsions were scanned at zero twist at $N=8$ on $6\times4$ for $\zeta=0$ and $1$ (Fig.~\ref{fig:sm-interactions}).
Adding a second-neighbor term $V_2=0.25V_1$ makes the triplet more stable (gap $0.105V_1$ at $s^2=0$ against $0.090V_1$): it is
present at both ends up to $s^2=0.9$, where its gap is $5.4$ times its splitting for band $B$ and $0.49$ times for band $A$. A
smooth exponential repulsion $V(r)=V_1e^{-(r-r_1)/r_1}$ truncated at $r\le3$ makes it less stable ($0.078V_1$): band $A$ has a gap
below its splitting at $s^2=0.5$ and no triplet from $0.6$ on, while band $B$ keeps a gap above its splitting at $0.6$ and has
no triplet from $0.7$ on. A pure second-neighbor repulsion gives no Laughlin triplet at any $s^2$ (the $s^2=0$ ground state is a
four-fold manifold in other sectors), so no ordering can be read. For $s^2\ge0.5$ band $A$ has the smaller gap wherever a triplet
remains; at $s^2=0.3$ with the $V_2$ term its gap is the larger one ($0.097V_1$ against $0.091V_1$). Wherever the boundary is
reached, band $A$ reaches it first; where it lies is set by how stable the FCI is to begin with.

\section{S7. Defect conventions and material values}

Equation~(2) of the main text is the convention of Ref.~\cite{SM-Sharma2024}. Refs.~\cite{SM-Ledwith2020,SM-Parker2026}
multiply the metric and the curvature by the area of the Brillouin zone, so that a uniform curvature equals $2\pi C$;
their indicator is $2\pi$ times ours. The values marked in Fig.~4 of the main text are: twisted MoTe$_2$, $T\approx0.07$ at $1.8^\circ$ and
zero displacement field rising to $0.26$ at $4$~meV, and $0.09$--$0.17$ at $2.0^\circ$ and $2.4^\circ$
(Ref.~\cite{SM-Sharma2024}, Fig.~12); magic-angle graphene at realistic interlayer tunnelling ratio
$\kappa\approx0.7$--$0.8$, indicator values $2.5$--$4.5$ (Ref.~\cite{SM-Ledwith2020}, Fig.~3(f)) and $2.8$--$4.3$
(Ref.~\cite{SM-Parker2026}, Fig.~4(d)), that is $T\approx0.4$--$0.7$. All are single-particle values read from published
figures and should be taken to one significant figure.

\end{document}